\documentclass[aps,prb,reprint,amsmath,amssymb,floatfix,longbibliography]{revtex4-2}

\usepackage[utf8]{inputenc}
\usepackage[T1]{fontenc}
\usepackage{graphicx}
\usepackage{dcolumn}
\usepackage{bm}
\usepackage{mathtools}
\newcommand{\ket}[1]{\left\lvert #1\right\rangle}
\newcommand{\bra}[1]{\left\langle #1\right\rvert}
\newcommand{\ketbra}[2]{\left\lvert #1\middle\rangle\!\middle\langle #2\right\rvert}
\usepackage{xcolor}
\usepackage[colorlinks=true,linkcolor=blue!60!black,citecolor=blue!60!black,urlcolor=blue!60!black]{hyperref}

\begin{document}

\title{Nuclear hyperpolarization through a coupled spin-1 and spin-1/2 electron pair: analytical theory for NV--P\texorpdfstring{$_1$}{1} centers in diamond}

\author{Shubham Kumar Debadatta}
\author{Suraj Halder}
\author{Sheetal Kumar Jain}
\email{skj@iisc.ac.in}
\affiliation{Solid State and Structural Chemistry Unit, Indian Institute of Science, Bengaluru 560012, India}

\date{\today}

\begin{abstract}
Optically pumped nitrogen-vacancy (NV) centers in diamond can hyperpolarize $^{13}$C nuclei at room temperature. Near $51$~mT the electron transitions of an NV center and a nearby substitutional-nitrogen (P$_1$) center cross, and at this level anti-crossing the dipolar-coupled pair polarizes the nuclei with no microwave irradiation. This transfer has been observed and simulated, but it has remained unclear which interaction sets the resonance field and which one drives the transfer. We answer both questions analytically for an NV--P$_1$--$^{13}$C cluster, using an effective Hamiltonian that is solved in closed form and confirmed by exact simulations. The treatment applies to any spin-1 and spin-1/2 electron pair at such a level anti-crossing. The transfer is resonant at two matching fields, which polarize the nucleus with opposite sign. Two parts of the NV--P$_1$ dipolar coupling remain effective at the anti-crossing. The secular part only shifts the two matching fields together, and the double-quantum part drives the transfer. The strength of this double-quantum part relative to the effective nuclear Larmor frequency decides whether a matching field exists and sets the separation of the matching fields and the extent, rate, and line width of the polarization transfer. In an ensemble of randomly oriented pairs at a given separation the secular and double-quantum parts vary together with orientation, so their effects on the matching fields largely compensate for the high-field line and add for the low-field one. The ensemble therefore shows a sharp high-field line and a broad low-field line.
\end{abstract}

\maketitle

\section{Introduction}
\label{sec:intro}

Dynamic nuclear polarization (DNP) enhances nuclear magnetic resonance (NMR) signals by transferring electron polarization to nuclei, usually under microwave irradiation~\cite{plainchont2018dynamic,hovav2010theoretical,jain2017off}. In diamond, optical pumping polarizes the nitrogen-vacancy (NV) center almost completely at room temperature~\cite{harrison2004optical,childress2006coherent,kim2025quantum}, which makes it a polarizing agent for $^{13}$C nuclei and, through them, for nano- to microscale NMR~\cite{sharma2019enhancement,yoon2019high,fischer2013bulk,scheuer2020dynamic,mindarava2021core,laraoui2010magnetometry,tetienne2021prospects,mamin2013nanoscale}. Transfer from an NV center to nearby $^{13}$C nuclei is governed by the static field and by the dipolar and hyperfine interactions~\cite{yoon2019high,mindarava2021core,tetienne2021prospects,ren2023demonstration,casabianca2011factors,kavtanyuk2022optical,shagieva2018microwave}.

In type-Ib diamond most nitrogen occupies substitutional sites as the neutral P$_1$ center, an electron spin $S=1/2$ at concentrations of tens to a few hundred ppm~\cite{loubser1978electron,bussandri2023p1,shimon2022large,nir2023nitrogen}, so every NV center sits in a P$_1$ bath far denser than itself. P$_1$ centers are optically inactive and are usually regarded as the main source of NV decoherence. Their abundance, however, makes NV--P$_1$ pairs at nanometer separations, with dipolar couplings of tens of kHz to MHz, generic~\cite{bussandri2023p1,pigliapochi2023dynamic,alfasi2019detection}. With $\mathbf{B}_0$ along the NV axis, the NV $\ket{0}\leftrightarrow\ket{-1}$ splitting decreases with field while the P$_1$ Zeeman splitting increases, and the two coincide near $51.2$~mT, where the pair exchanges polarization by cross relaxation~\cite{lazda2021cross,henshaw2019carbon}. This value neglects the hyperfine coupling of the P$_1$ electron to its $^{14}$N; with it, a P$_1$ whose Jahn--Teller axis lies along $\mathbf{B}_0$ and whose $^{14}$N is in $m_I=0$ crosses at $51.12$~mT (Appendix~\ref{app:P1N}), the case treated here. At this field the NV--P$_1$ dipolar coupling mixes the degenerate states of the pair, and nearby $^{13}$C nuclei can be polarized through the coupled electron pair~\cite{shimon2022large,pigliapochi2023dynamic,henshaw2019carbon}. The position of this level anti-crossing is fixed by the NV zero-field splitting and the P$_1$ hyperfine structure, and its strength and width by the distribution of NV--P$_1$ separations and orientations, that is, by the P$_1$ concentration~\cite{wunderlich2018investigation}.

Two electrons and one nucleus form the minimal system of the cross effect, which is regarded as the most effective DNP mechanism for spin-$1/2$ radicals at high field~\cite{kundu2019theoretical,leavesley2017effect,equbal2019cross,hovav2012theoretical,thurber2012theory,karabanov2018many,pang2022unified}. There the two electrons are coupled by the flip-flop part of their dipolar interaction. The NV--P$_1$ pair differs. The NV center has spin~1 and a zero-field splitting, and at the $51$~mT crossing the two matched transitions are coupled by the double-quantum part of the dipolar tensor. DNP through coupled NV--P$_1$ pairs has been observed and modeled numerically~\cite{pigliapochi2023dynamic,henshaw2019carbon}, and level anti-crossings in DNP are commonly described by the Landau--Zener model~\cite{thurber2012theory}. Related schemes use modulated continuous-wave control~\cite{casanova2019modulated} or sudden thermal jumps~\cite{meriles2022microwave}, and coupled NV--NV~\cite{tetienne2021prospects,wunderlich2021robust,munuera2023high,lee2023dressed} and NV--P$_1$~\cite{pigliapochi2023dynamic,lazda2021cross,henshaw2019carbon,espinos2024enhancing} ensembles are under active study. An analytical account of the transfer is missing. It is unclear which coupling sets the matching field and which one drives the transfer. The rate and extent of transfer to a weakly coupled $^{13}$C have not been derived, nor have the NV--P$_1$ separations that these conditions require.

\begin{figure*}[tp]
    \centering
    \includegraphics[width=\textwidth]{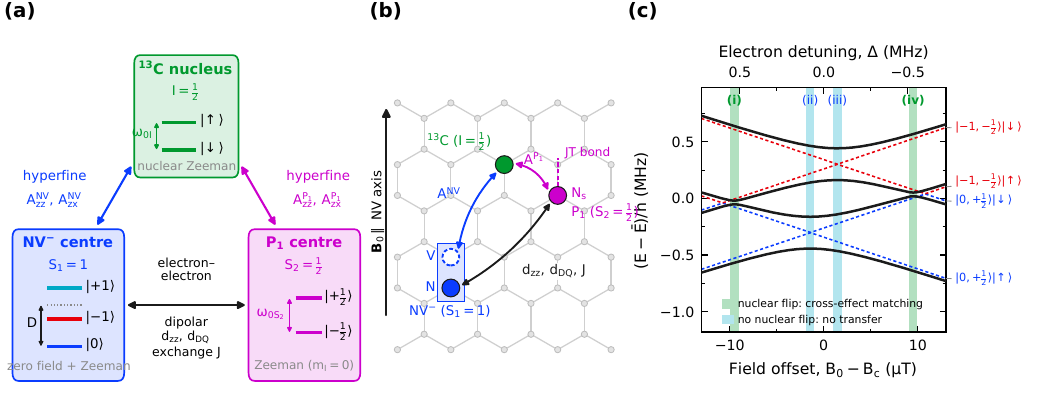}
    \caption{The NV--P$_1$--$^{13}$C cluster. (a) Coupling graph of Eq.~\eqref{Lab_frame_Hamiltonian}. (b) Defect geometry, with $\mathbf{B}_0$ along the NV axis; dashed bond, P$_1$ Jahn--Teller axis. (c) Energy levels near the anti-crossing, relative to their mean $\bar{E}$ (bottom axis, field offset from the center field $B_{\mathrm{c}}$ of Eq.~\eqref{dZQ_translation}; top axis, detuning $\Delta$); solid, exact; dotted, without the double-quantum dipolar coupling. Anti-crossings (ii) and (iii) conserve the $^{13}$C spin projection. Anti-crossings (i) and (iv) flip it; they are the two cross-effect matching points of Eq.~\eqref{matching_roots} and polarize the $^{13}$C with opposite sign. $A^{\mathrm{NV}}=100$~kHz, $A^{\mathrm{P_1}}=50$~kHz, $d_{\mathrm{DQ}}=0.20$~MHz, and $d_{zz}=J=0$ [Eq.~\eqref{dip_def}].}
    \label{fig:LAC}
\end{figure*}

Here we give this account for one NV center, one P$_1$ center with its $^{14}$N nucleus in $m_I=0$, and one $^{13}$C nucleus with hyperfine couplings of up to a few hundred kHz. A pseudo-spin description reduces the cluster to a $4\times4$ effective Hamiltonian, which we solve in closed form (Sec.~\ref{sec:theory}). The description is not specific to diamond and holds for any spin-1 center with an axial zero-field splitting that is coupled to a spin-$1/2$ electron. Exact simulations confirm the solution and identify the role of each coupling (Sec.~\ref{sec:results}). The transfer is resonant at two matching fields, which polarize the nucleus with opposite sign. The secular part of the NV--P$_1$ dipolar coupling only shifts the two matching fields together and is indistinguishable from exchange. The double-quantum part alone drives the transfer. Its strength relative to the effective nuclear Larmor frequency, expressed by a single parameter $\kappa$, fixes the existence of matching, the separation of the matching fields, the transferable polarization, the rate, and the line widths, and the rate is maximal when this strength equals half that frequency. Both parts derive from one tensor and vary together with the orientation of the pair. In an orientational ensemble at a given separation their effects on the matching fields therefore largely compensate for the high-field line and add for the low-field one, which sharpens the former and smears the latter. The NV and P$_1$ hyperfine couplings enter the drive through one combined factor, and a Fourier analysis of the buildup separates the couplings line by line. The other $^{14}$N projections and orientations of the P$_1$ center obey the same equations at shifted fields (Appendix~\ref{app:P1N}). These conditions single out NV--P$_1$ pairs about $6$~nm apart as the efficient ones. Section~\ref{sec:discussion} gives the conditions for efficient transfer and the limitations of the model.

\section{Theoretical Analysis}
\label{sec:theory}

The cluster consists of an NV center ($S_1=1$), a P$_1$ center ($S_2=1/2$), and a $^{13}$C nucleus ($I=1/2$) [Figs.~\ref{fig:LAC}(a) and \ref{fig:LAC}(b)]. With $\mathbf{B}_0$ along the NV axis, its Hamiltonian is
\begin{align}
   \label{Lab_frame_Hamiltonian}
   H={}&DS_{1z}^2+\omega_{0S_1}S_{1z}+\omega_{0S_2}S_{2z}-\omega_{0I}I_z \notag\\
   &+S_{1z}\big(A_{zz}^{\mathrm{NV}}I_z+A_{zx}^{\mathrm{NV}}I_x\big)
    +S_{2z}\big(A_{zz}^{\mathrm{P_1}}I_z+A_{zx}^{\mathrm{P_1}}I_x\big) \notag\\
   &+b\big[\mathbf{S}_1\!\cdot\!\mathbf{S}_2-3(\mathbf{S}_1\!\cdot\!\hat{\mathbf{r}})(\mathbf{S}_2\!\cdot\!\hat{\mathbf{r}})\big]
    -2J\,\mathbf{S}_1\!\cdot\!\mathbf{S}_2 .
\end{align}
Here $D$ is the NV zero-field splitting, and $\omega_{0S_1}$, $\omega_{0S_2}$, $\omega_{0I}$ are the positive Zeeman frequencies of the NV, the P$_1$, and the $^{13}$C. We use $D/2\pi=2.870$~GHz at room temperature~\cite{acosta2010temperature,doherty2013nitrogen} and equal $g$-factors for the two electrons, $g_1=g_2=2.00232$, so that $\omega_{0S_1}=\gamma_eB_0$ with $\gamma_e=g\mu_B/\hbar$. The hyperfine coupling of the P$_1$ electron to its $^{14}$N nucleus ($I=1$) splits the P$_1$ resonance into three lines, one per projection $m_I$, whose positions depend on whether the Jahn--Teller axis of the center~\cite{ammerlaan1981reorientation, loubser1978electron} is parallel to $\mathbf{B}_0$ (case~1, one quarter of the centers) or inclined to it (case~2, three quarters). We take the case-1, $m_I=0$ line as the reference, for which $\omega_{0S_2}=\gamma_eB_0+\delta_0$ with the second-order hyperfine shift $\delta_0/2\pi=4.61$~MHz (Appendix~\ref{app:P1N}). All other species obey the same equations with $\delta_0\to\delta_m$ (Table~\ref{tab:P1_cases}, Sec.~\ref{sec:discussion}). Throughout, values in kHz or MHz denote $\omega/2\pi$. $A^{\mathrm{NV}}$ and $A^{\mathrm{P_1}}$ are the hyperfine couplings of the $^{13}$C to the two electrons. Only their secular ($zz$) and pseudo-secular ($zx$) components are kept, and the pseudo-secular components of the two electrons are taken along the same axis $x$. The general case is noted in Sec.~\ref{sec:pseudospin}. The NV--P$_1$ dipolar coupling has strength $b=\frac{\mu_0}{4\pi}\frac{\gamma_1\gamma_2\hbar}{r^3}$ and direction $\hat{\mathbf{r}}=(\vartheta,\varphi_r)$ relative to $\mathbf{B}_0$, and $J$ is the isotropic exchange coupling. Apart from the values of $D$, the $g$-factors, and $\delta_0$, Eq.~\eqref{Lab_frame_Hamiltonian} describes any spin-1 center with an axial zero-field splitting that is coupled to a spin-$1/2$ electron and a spin-$1/2$ nucleus, with $\mathbf{B}_0$ along the zero-field axis. The results below carry over to such a system with its own parameters.

The NV $\ket{0}\leftrightarrow\ket{-1}$ gap, $D-\omega_{0S_1}$, falls with field while the P$_1$ gap $\omega_{0S_2}$ rises. We define the detuning $\Delta=D-\omega_{0S_1}-\omega_{0S_2}=D-\delta_0-2\gamma_eB_0$. The two gaps cross at $\Delta=0$, that is, at $B_0=(D-\delta_0)/2\gamma_e=51.122$~mT. The $^{13}$C splits the crossing into four anti-crossings [Fig.~\ref{fig:LAC}(c)], two of which are the matching conditions of Sec.~\ref{sec:coherent}.

We transform Eq.~\eqref{Lab_frame_Hamiltonian} to a doubly rotating frame with $U(t)=\exp[i(D-\omega_{0S_1})(S_{1z}-S_{2z})t]$, in which the two electron spins rotate about $z$ at the same rate in opposite senses. In this frame the double-quantum operators $S_{1\pm}S_{2\pm}$ are static. The dipolar and exchange flip-flops $S_{1\pm}S_{2\mp}$ oscillate at $2(D-\omega_{0S_1})\approx2.87$~GHz, and $S_{1z}S_{2\pm}$ and $S_{1\pm}S_{2z}$ at $\approx1.43$~GHz. We drop these oscillating terms (rotating-wave approximation). At second order they shift the detuning and the dipolar couplings by an amount of order $b^2/(D-\omega_{0S_1})$, a fraction $b/(D-\omega_{0S_1})<0.5\%$ of $b$ for $r\geq2$~nm. The dipolar tensor then contributes only its secular and double-quantum parts, and the exchange only its secular part. A rotation of $S_2$ about $z$ by $2\varphi_r+\pi$ makes the double-quantum coefficient real and positive and leaves the other retained terms unchanged, so that
\begin{equation}
    \begin{aligned}
        H_{\mathrm{rot}}\simeq{}&DS_{1z}^2+DS_{1z}-\Delta S_{2z}-\omega_{0I}I_z\\
        &+S_{1z}\big(A_{zz}^{\mathrm{NV}}I_z+A_{zx}^{\mathrm{NV}}I_x\big)\\
        &+S_{2z}\big(A_{zz}^{\mathrm{P_1}}I_z+A_{zx}^{\mathrm{P_1}}I_x\big)\\
        &+2(d_{zz}-J)S_{1z}S_{2z}\\
        &+\tfrac{1}{2}\,d_{\mathrm{DQ}}\big(S_{1+}S_{2+}+S_{1-}S_{2-}\big),
    \end{aligned}\label{H_doubly_rotating}
\end{equation}
with the secular and double-quantum dipolar couplings
\begin{equation}
d_{zz}=\frac{b}{2}\big(1-3\cos^2\vartheta\big),\qquad d_{\mathrm{DQ}}=\frac{3b}{2}\sin^2\vartheta .
\label{dip_def}
\end{equation}
They span $d_{zz}\in[-b,\,b/2]$ and $d_{\mathrm{DQ}}\in[0,\,3b/2]$ and are tied by $d_{\mathrm{DQ}}-d_{zz}=b$.

\subsection{Effective Hamiltonian in the doubly tilted frame}
\label{sec:pseudospin}

Near the anti-crossing, $|\Delta|\ll D$, we treat the NV levels $\ket{0}$ and $\ket{-1}$ as a pseudo-spin-$1/2$ $\sigma_1$, as in the previous study~\cite{debadatta2024dynamic},
and drop $\ket{+1}$, which lies $2D$ above them in the rotating frame. The states are labeled by energy, $\ket{-1}\equiv\ket{+\tfrac{1}{2}}_{\sigma}$ and $\ket{0}\equiv\ket{-\tfrac{1}{2}}_{\sigma}$, as for the P$_1$. Writing the spin-1 operators in terms of $\sigma_1$ [Eq.~\eqref{Conversion_Relations}, Appendix~\ref{app:pseudospin}], Eq.~\eqref{H_doubly_rotating} becomes
\begin{equation}
\begin{aligned}
    H_{\mathrm{red}}={}&-(\Delta+d_{zz}-J)S_{2z}\\
    &-\Big(\omega_{0I}+\frac{A_{zz}^{\mathrm{NV}}}{2}\Big) I_{z}-\frac{A_{zx}^{\mathrm{NV}}}{2} I_{x}\\
    &-\sigma_{1z}\big(A_{zz}^{\mathrm{NV}}I_z+A_{zx}^{\mathrm{NV}}I_x\big)\\
    &+S_{2z}\big(A_{zz}^{\mathrm{P_1}}I_z+A_{zx}^{\mathrm{P_1}}I_x\big)\\
    &-2(d_{zz}-J)\sigma_{1z}S_{2z}\\
    &+\frac{d_{\mathrm{DQ}}}{\sqrt{2}}\big(\sigma_{1+}S_{2-}+\sigma_{1-}S_{2+}\big).
\end{aligned}
\label{H_doubly_rotating_eff}
\end{equation}
This is the Hamiltonian of two coupled spin-$1/2$ electrons and one nucleus. Because the NV states are labeled by energy, $\sigma_{1\pm}=S_{1\mp}/\sqrt{2}$, and the double-quantum dipolar term of Eq.~\eqref{H_doubly_rotating} becomes a flip-flop, that is, a zero-quantum term, of the pseudo-spins $\sigma_1$ and $S_2$. Its coupling keeps the name $d_{\mathrm{DQ}}$. The static nuclear terms in $A^{\mathrm{NV}}$ arise from the mean NV projection of the doublet, $\langle S_{1z}\rangle=-\tfrac{1}{2}$ (Appendix~\ref{app:pseudospin}).

The $\sigma_1\otimes S_2$ space separates by the total pseudo-spin projection $m_{\sigma}+m_{S_2}$ into the $\Delta$ subspace with projection $0$, $\ket{+\tfrac{1}{2}}_{\Delta}\equiv\ket{-1,-\tfrac{1}{2}}$ and $\ket{-\tfrac{1}{2}}_{\Delta}\equiv\ket{0,+\tfrac{1}{2}}$, and the $\Sigma$ subspace with projections $\pm1$, $\ket{+\tfrac{1}{2}}_{\Sigma}\equiv\ket{-1,+\tfrac{1}{2}}$ and $\ket{-\tfrac{1}{2}}_{\Sigma}\equiv\ket{0,-\tfrac{1}{2}}$. They are the zero- and double-quantum subspaces of the pseudo-spins and carry the spin-$1/2$ operators $S^{\Delta}$ and $S^{\Sigma}$. The cross effect takes place in the $\Delta$ subspace. Only its two states are degenerate in the laboratory frame at zero detuning, $\Delta=0$, whereas those of the $\Sigma$ subspace lie $2(D-\omega_{0S_1})\approx2.87$~GHz apart. Written in these operators, Eq.~\eqref{H_doubly_rotating_eff} is block diagonal in the two subspaces [Eqs.~\eqref{H_eff_Qualitative}--\eqref{H_eff_Split_3}, Appendix~\ref{app:pseudospin}]. The $\Sigma$ block contains no transverse electron term, so $S_z^{\Sigma}$ is conserved and no electron coherence can form in it. For the pumped state, a population in $\ket{0,-\tfrac{1}{2}}$ with an unpolarized nucleus, the block is stationary and contributes no polarization (Sec.~\ref{sec:res_setup}). We drop it, together with a constant, and obtain
\begin{align}
     H_{\mathrm{eff}}={}&-\Big(\omega_{0I}+\frac{A_{zz}^{\mathrm{NV}}}
    {2}\Big)I_z-\frac{A_{zx}^{\mathrm{NV}}}{2}I_x \notag\\
    &+(\Delta + d_{zz} -J) S_z^\Delta+\sqrt{2}\,d_{\mathrm{DQ}}S_x^\Delta \notag\\
    &+S_z^{\Delta}\big(A_{zz}^{\Delta}I_z+A_{zx}^{\Delta}I_x\big),
    \label{H_eff_ZQ}
\end{align}
with $A^{\Delta}=-(A^{\mathrm{NV}}+A^{\mathrm{P_1}})$ for both the $zz$ and $zx$ components. This is a two-spin-$1/2$ problem in which each spin sees a longitudinal and a static transverse field. $H_{\mathrm{eff}}$ is the part of $H_{\mathrm{red}}$ that carries the polarization transfer to the $^{13}$C. It has the form of the NOVEL (nuclear orientation via electron spin locking) Hamiltonian with a resonance offset~\cite{henstra2008theory,jain2017off},
with $\sqrt{2}\,d_{\mathrm{DQ}}$ in the role of the spin-lock field and $\Delta+d_{zz}-J$ in that of the microwave offset. As in NOVEL, the transfer is analyzed in a tilted frame and is resonant when the two effective fields match.

The dipolar tensor thus acts through two couplings. The secular coupling $d_{zz}$ adds to the detuning, together with $-J$. The double-quantum coupling $d_{\mathrm{DQ}}$ is the only transverse electron coupling and opens the gap $\sqrt{2}\,d_{\mathrm{DQ}}$ between $\ket{-1,-\tfrac{1}{2}}$ and $\ket{0,+\tfrac{1}{2}}$. This transition is a flip-flop in energy, but it lowers both $m_{S_1}$ and $m_{S_2}$. The NV and P$_1$ hyperfine fields at the $^{13}$C therefore change in the same sense, and the hyperfine contrast $A^{\Delta}$ is the sum of the two couplings, not the difference found for the cross effect between two spin-$1/2$ electrons. This holds for collinear pseudo-secular components. If the two transverse hyperfine vectors enclose an angle $\psi$, the secular contrast $A^{\Delta}_{zz}$ is unchanged and the pseudo-secular contrast becomes the vector sum $|A^{\mathrm{NV}}_{zx}+A^{\mathrm{P_1}}_{zx}e^{i\psi}|$, which falls to the difference at $\psi=\pi$.

\begin{figure*}[tp]
    \centering
    \includegraphics[width=\textwidth]{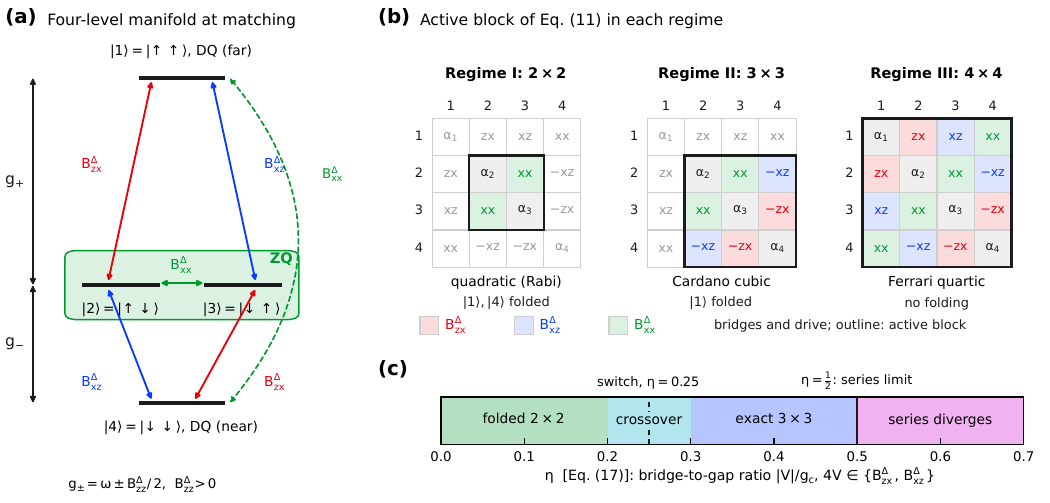}
    \caption{Four-level structure of the doubly tilted Hamiltonian and its coupling regimes.
    (a) Diagonal energies $\alpha_a$ of Eq.~\eqref{H_matrix} at matching for $B^{\Delta}_{zz}>0$, with the drive $B^{\Delta}_{xx}$ and the bridges $B^{\Delta}_{zx}$ and $B^{\Delta}_{xz}$. The near DQ state $\ket{4}$ lies $g_{-}$ below the ZQ pair and the far state $\ket{1}$ lies $g_{+}$ above it.
    (b) Active block (outlined) in each regime, the remaining DQ states being folded in with Eq.~\eqref{vanVleck}. The labels zx, xz, and xx denote $\tfrac14B^{\Delta}_{zx}$, $\tfrac14B^{\Delta}_{xz}$, and $\tfrac14B^{\Delta}_{xx}$.
    (c) Description used against the bridge-to-gap ratio $\eta$ [Eq.~\eqref{regimeI_cond}]. The switch is made at $\eta=0.25$, the center of the crossover band in which the relative error of the folded description rises from $4\%$ to $9\%$ (Appendix~\ref{app:switching}).}
    \label{fig:regimes}
\end{figure*}

We transform to a doubly tilted frame, denoted by a tilde, with $U_I(\theta) = e^{-i\theta I_y}$ and $U_{\Delta}(\phi) = e^{-i\phi S_y^\Delta}$, which align the effective field of each spin along $z$,
\begin{align}
    \widetilde{H}_{\mathrm{eff}} ={}& U^{-1}_I U^{-1}_\Delta H_{\mathrm{eff}} U_\Delta U_I \notag\\
    ={}& \omega^\Delta_{\mathrm{eff}}S_z^{\Delta}  + \omega^I_{\mathrm{eff}}I_z+ B_{zz}^{\Delta}S_z^{\Delta}I_z+B_{xx}^{\Delta}S_x^{\Delta}I_x \notag\\
    &+B_{zx}^{\Delta}S_z^{\Delta}I_x+ B_{xz}^{\Delta}S_x^{\Delta}I_z ,
    \label{H_eff_doubly_tilted}
\end{align}
with effective frequencies
\begin{equation}
\begin{aligned}
\omega^I_{\mathrm{eff}} &= \sqrt{\Big(\omega_{0I} + \frac{A_{zz}^{\mathrm{NV}}}{2}\Big)^2 + \Big(\frac{A_{zx}^{\mathrm{NV}}}{2}\Big)^2},\\
\omega^\Delta_{\mathrm{eff}} &= \sqrt{2d_{\mathrm{DQ}}^{2} + (\Delta + d_{zz} - J)^2},
\end{aligned}
\label{omega_eff}
\end{equation}
and angles fixed by $c_{\theta} = -(\omega_{0I} + A_{zz}^{\mathrm{NV}}/2)/\omega^I_{\mathrm{eff}}$, $s_{\theta} = -(A_{zx}^{\mathrm{NV}}/2)/\omega^I_{\mathrm{eff}}$, $c_{\phi} = (\Delta + d_{zz} - J)/\omega^\Delta_{\mathrm{eff}}$, and $s_{\phi} = \sqrt{2}\,d_{\mathrm{DQ}}/\omega^\Delta_{\mathrm{eff}}$, where $c$ and $s$ denote cosine and sine and $\phi\in[0,\pi]$. Because the nuclear Zeeman term enters as $-\omega_{0I}I_z$, the effective nuclear field points along $-z$, and $\theta\simeq\pi$ whenever $|A^{\mathrm{NV}}_{zx}|\ll2\omega_{0I}+A^{\mathrm{NV}}_{zz}$. At $B_0=51.1$~mT, $\omega_{0I}/2\pi\approx547$~kHz, so that for $A^{\mathrm{NV}}_{zz}=A^{\mathrm{NV}}_{zx}=100$~kHz one finds $|s_{\theta}|=0.083$. The effective couplings are
\begin{equation}
\begin{aligned}
  B_{zz}^{\Delta}&=c_{\phi}\big(A_{zz}^{\Delta}c_{\theta} + A_{zx}^{\Delta}s_{\theta}\big),\\
  B_{xx}^{\Delta}&=s_{\phi}\big(A_{zz}^{\Delta}s_{\theta}-A_{zx}^{\Delta}c_{\theta}\big),\\
  B_{zx}^{\Delta}&=c_{\phi}\big(-A_{zz}^{\Delta}s_{\theta}+A_{zx}^{\Delta}c_{\theta}\big),\\
  B_{xz}^{\Delta}&=-s_{\phi}\big(A_{zz}^{\Delta}c_{\theta}+A_{zx}^{\Delta}s_{\theta}\big).
\end{aligned}
\label{eff_couplings}
\end{equation}
Each coupling in Eq.~\eqref{eff_couplings} is the product of an electron factor, $c_{\phi}$ or $s_{\phi}$, and a nuclear factor. The four are therefore not independent and obey an identity that simplifies the dressed drive in Sec.~\ref{sec:coherent} [Eq.~\eqref{Bxx_red}],
\begin{equation}
B^{\Delta}_{zz}B^{\Delta}_{xx}=B^{\Delta}_{zx}B^{\Delta}_{xz}.
\label{rank_one}
\end{equation}

In the product basis of $S^{\Delta}\otimes I$ quantized along the tilted axes,
\begin{equation}
\ket{1}=\ket{\uparrow\uparrow},\quad \ket{2}=\ket{\uparrow\downarrow},\quad \ket{3}=\ket{\downarrow\uparrow},\quad \ket{4}=\ket{\downarrow\downarrow},
\label{basis_4}
\end{equation}
Eq.~\eqref{H_eff_doubly_tilted} is the real symmetric matrix
\begin{equation}
\widetilde{H}_{\mathrm{eff}}=
\begin{pmatrix}
\alpha_1 & \tfrac14B^{\Delta}_{zx} & \tfrac14B^{\Delta}_{xz} & \tfrac14B^{\Delta}_{xx}\\[3pt]
\tfrac14B^{\Delta}_{zx} & \alpha_2 & \tfrac14B^{\Delta}_{xx} & -\tfrac14B^{\Delta}_{xz}\\[3pt]
\tfrac14B^{\Delta}_{xz} & \tfrac14B^{\Delta}_{xx} & \alpha_3 & -\tfrac14B^{\Delta}_{zx}\\[3pt]
\tfrac14B^{\Delta}_{xx} & -\tfrac14B^{\Delta}_{xz} & -\tfrac14B^{\Delta}_{zx} & \alpha_4
\end{pmatrix},
\label{H_matrix}
\end{equation}
with the diagonal energies
\begin{equation}
\begin{aligned}
\alpha_1&=\tfrac12\big(\omega^{\Delta}_{\mathrm{eff}}+\omega^{I}_{\mathrm{eff}}\big)+\tfrac14B^{\Delta}_{zz},\\
\alpha_2&=\tfrac12\big(\omega^{\Delta}_{\mathrm{eff}}-\omega^{I}_{\mathrm{eff}}\big)-\tfrac14B^{\Delta}_{zz},\\
\alpha_3&=-\tfrac12\big(\omega^{\Delta}_{\mathrm{eff}}-\omega^{I}_{\mathrm{eff}}\big)-\tfrac14B^{\Delta}_{zz},\\
\alpha_4&=-\tfrac12\big(\omega^{\Delta}_{\mathrm{eff}}+\omega^{I}_{\mathrm{eff}}\big)+\tfrac14B^{\Delta}_{zz}.
\end{aligned}
\label{alphas}
\end{equation}
The four couplings play distinct roles. $B^{\Delta}_{zz}$ is diagonal and shifts the levels. $B^{\Delta}_{xx}$ is the drive. It exchanges $\ket{2}$ and $\ket{3}$, which have opposite projections of pseudo-spin and nucleus (flip-flop), and it connects $\ket{1}$ and $\ket{4}$, which have equal projections (flip-flip). The pseudo-secular couplings $B^{\Delta}_{zx}$ and $B^{\Delta}_{xz}$, which we call the bridges, connect the two pairs, so Eq.~\eqref{H_matrix} does not separate into independent blocks. We call $\{\ket{2},\ket{3}\}$ the zero-quantum (ZQ) subspace and $\{\ket{1},\ket{4}\}$ the double-quantum (DQ) subspace of $S^{\Delta}\otimes I$.

\subsection{Matching condition and coupling regimes}
\label{sec:coherent}

When $\alpha_2=\alpha_3$ the ZQ states $\ket{2}$ and $\ket{3}$ are degenerate and the flip-flop $B^{\Delta}_{xx}$ exchanges them resonantly. This is the matching condition,
\begin{equation}
\omega^{\Delta}_{\mathrm{eff}}=\omega^{I}_{\mathrm{eff}}.
\label{matching_condition}
\end{equation}
It is met at two detunings,
\begin{equation}
\Delta+d_{zz}-J=\pm\sqrt{\big(\omega^{I}_{\mathrm{eff}}\big)^{2}-2d_{\mathrm{DQ}}^{2}},
\label{matching_roots}
\end{equation}
the matching points (i) and (iv) of Fig.~\ref{fig:LAC}(c). They exist only for $\sqrt{2}\,d_{\mathrm{DQ}}\leq\omega^{I}_{\mathrm{eff}}$. The two roots have opposite signs of $c_{\phi}$, hence of $B^{\Delta}_{zz}$ and $B^{\Delta}_{zx}$ [Eq.~\eqref{eff_couplings}], and transfer polarization of opposite sign.

At matching, $\omega^{I}_{\mathrm{eff}}=\omega^{\Delta}_{\mathrm{eff}}\equiv\omega$, the diagonal energies become
\begin{equation}
\alpha_1=\omega+\tfrac14B^{\Delta}_{zz},\quad \alpha_2=\alpha_3=-\tfrac14B^{\Delta}_{zz},\quad \alpha_4=-\omega+\tfrac14B^{\Delta}_{zz}.
\label{alphas_match}
\end{equation}
Thus, the DQ states are $2\omega$ apart, and the ZQ pair lies $g_{+}$ below $\ket{1}$ and $g_{-}$ above $\ket{4}$ [Fig.~\ref{fig:regimes}(a)], with $g_{\pm}=\omega\pm\tfrac12B^{\Delta}_{zz}$. Only the smaller of these two gaps,
\begin{equation}
g_{\mathrm{c}}=\omega-\tfrac12|B^{\Delta}_{zz}|=\min(g_{+},g_{-}),
\label{g_closing}
\end{equation}
can close. We call the DQ state on the far side of this gap the near DQ state. It is $\ket{4}$ for $B^{\Delta}_{zz}>0$ and $\ket{1}$ for $B^{\Delta}_{zz}<0$. Because $B^{\Delta}_{zz}$ has opposite signs at the two matching fields, the near DQ state is $\ket{4}$ at one of them and $\ket{1}$ at the other. The size of the bridges relative to $g_{\mathrm{c}}$ decides how many states take part and which closed-form solution applies. Figure~\ref{fig:regimes}(b) shows the block of Eq.~\eqref{H_matrix} that is kept in each of the three resulting regimes. We take $B^{\Delta}_{zz}>0$; the other case follows by exchanging $\ket{1}\leftrightarrow\ket{4}$ and $g_{+}\leftrightarrow g_{-}$.

\subsubsection{Regime I: weak bridges, \texorpdfstring{$2\times2$}{2x2} block}
\label{sec:regimeI}

Regime~I rests on two conditions, each comparing an off-diagonal element of Eq.~\eqref{H_matrix} with the energy gap it spans. The bridges, with elements $\tfrac14B^{\Delta}_{zx}$ and $\tfrac14B^{\Delta}_{xz}$, couple the ZQ pair to the near DQ state across $g_{\mathrm{c}}$, and the element $\tfrac14B^{\Delta}_{xx}$ couples the two DQ states across their splitting $2\omega$. Both ratios must be small,
\begin{equation}
\begin{aligned}
&\eta\equiv\frac{\max\big(|B^{\Delta}_{zx}|,|B^{\Delta}_{xz}|\big)}{4g_{\mathrm{c}}}\ll1\quad\text{(bridges)},\\
&\frac{|B^{\Delta}_{xx}|}{8\omega}\ll1\quad\text{(drive)}.
\end{aligned}
\label{regimeI_cond}
\end{equation}
The DQ states are then only weakly admixed, and the dynamics reduce to the ZQ block,
\begin{equation}
\widetilde{H}_{\mathrm{ZQ}}=
\begin{pmatrix}\alpha_2 & \tfrac14B^{\Delta}_{xx}\\ \tfrac14B^{\Delta}_{xx} & \alpha_3\end{pmatrix}.
\label{H_ZQ_block}
\end{equation}
This $2\times2$ problem is the pure cross-effect channel, with $B^{\Delta}_{xx}$ the flip-flop drive. With the mismatch $\delta\equiv\omega^{\Delta}_{\mathrm{eff}}-\omega^{I}_{\mathrm{eff}}=\alpha_2-\alpha_3$, its eigenvalues are
\begin{equation}
E_{\pm}=\frac{\alpha_2+\alpha_3}{2}\pm\frac{\Omega}{2},\qquad
\Omega=\sqrt{\delta^{2}+\tfrac{1}{4}\big(B^{\Delta}_{xx}\big)^{2}}.
\label{E_pm}
\end{equation}
Population oscillates between pseudo-spin and nucleus at the generalized Rabi frequency $\Omega$, with an amplitude that is Lorentzian in $\delta$ [Eq.~\eqref{P_rabi}]. At matching, $\Omega=|B^{\Delta}_{xx}|/2$ and the exchange is complete at
\begin{equation}
t_{\max}=\frac{2\pi}{|B^{\Delta}_{xx}|}.
\label{t_max}
\end{equation}

The ZQ block neglects the bridges. Their effect is small in Regime~I but not negligible on the scale of the matching lines. We include them by van Vleck folding~\cite{bravyi2011schrieffer} of the remote states $k$ into the active block. With $H_{ab}$ the elements of Eq.~\eqref{H_matrix},
\begin{equation}
\begin{aligned}
H^{\mathrm{dr}}_{ab}={}&H_{ab}+\frac{1}{2}\sum_{k}H_{ak}H_{kb}\\
&\times\left(\frac{1}{H_{aa}-H_{kk}}+\frac{1}{H_{bb}-H_{kk}}\right),
\end{aligned}
\label{vanVleck}
\end{equation}
here with $a,b\in\{2,3\}$ and $k\in\{1,4\}$. At matching the block keeps the form of Eq.~\eqref{H_ZQ_block} with dressed elements
\begin{equation}
\begin{aligned}
\alpha^{\mathrm{dr}}_2&=-\frac{B^{\Delta}_{zz}}{4}+\frac{\big(B^{\Delta}_{xz}\big)^2}{16g_{-}}-\frac{\big(B^{\Delta}_{zx}\big)^2}{16g_{+}},\\
\alpha^{\mathrm{dr}}_3&=-\frac{B^{\Delta}_{zz}}{4}+\frac{\big(B^{\Delta}_{zx}\big)^2}{16g_{-}}-\frac{\big(B^{\Delta}_{xz}\big)^2}{16g_{+}},
\end{aligned}
\label{alpha_red}
\end{equation}
and
\begin{equation}
\begin{aligned}
B^{\Delta,\mathrm{dr}}_{xx}&=B^{\Delta}_{xx}+\frac{B^{\Delta}_{zx}B^{\Delta}_{xz}}{4}\left(\frac{1}{g_{-}}-\frac{1}{g_{+}}\right)\\
&=B^{\Delta}_{xx}\,\frac{4\omega^{2}}{4\omega^{2}-\big(B^{\Delta}_{zz}\big)^{2}},
\end{aligned}
\label{Bxx_red}
\end{equation}
the last form using Eq.~\eqref{rank_one}. The eigenvalues follow from Eq.~\eqref{E_pm} with the dressed elements.

The bridges thus have three effects, all resolved in the spectra of Sec.~\ref{sec:res_spectrum}. First, the transformation that folds the DQ states also rotates the initial state and the observable, at first order in the bridges. This changes the amplitudes of the transfer but not its frequencies [Eq.~\eqref{FT_amplitudes}], and it is the largest of the three. Second, the dressing shifts the two ZQ levels unequally,
\begin{equation}
\alpha^{\mathrm{dr}}_2-\alpha^{\mathrm{dr}}_3=\frac{\omega\Big[\big(B^{\Delta}_{xz}\big)^2-\big(B^{\Delta}_{zx}\big)^2\Big]}{2\Big[4\omega^{2}-\big(B^{\Delta}_{zz}\big)^{2}\Big]},
\label{ZQ_splitting}
\end{equation}
so that, unless $|B^{\Delta}_{xz}|=|B^{\Delta}_{zx}|$, the matching field is displaced by this second-order detuning. Third, it renormalizes the drive [Eq.~\eqref{Bxx_red}] by a factor that is unity at $B^{\Delta}_{zz}=0$, where the paths through $\ket{1}$ and $\ket{4}$ cancel, and grows as $B^{\Delta}_{zz}$ moves the ZQ pair toward one DQ state, that is, toward Regime II.

\subsubsection{Regime II: one closing gap, \texorpdfstring{$3\times3$}{3x3} block}
\label{sec:regimeII}

As $|B^{\Delta}_{zz}|$ approaches $2\omega$, $g_{\mathrm{c}}$ closes and $\eta$ grows. For $\eta>0.25$ (Appendix~\ref{app:switching}) the near DQ state $\ket{4}$ is kept with the ZQ pair, and only $\ket{1}$, which lies $g_{+}>\omega$ away, is folded in with Eq.~\eqref{vanVleck} ($k=1$). This gives the effective $3\times3$ Hamiltonian
\begin{equation}
\widetilde{H}{}^{\mathrm{dr}}_{\mathrm{eff}}=
\begin{pmatrix}
\alpha'^{\,\mathrm{dr}}_2 & \tfrac14B'^{\,\Delta,\mathrm{dr}}_{xx} & -\tfrac14B'^{\,\Delta,\mathrm{dr}}_{xz}\\[3pt]
\tfrac14B'^{\,\Delta,\mathrm{dr}}_{xx} & \alpha'^{\,\mathrm{dr}}_3 & -\tfrac14B'^{\,\Delta,\mathrm{dr}}_{zx}\\[3pt]
-\tfrac14B'^{\,\Delta,\mathrm{dr}}_{xz} & -\tfrac14B'^{\,\Delta,\mathrm{dr}}_{zx} & \alpha'^{\,\mathrm{dr}}_4
\end{pmatrix}.
\label{H_3x3}
\end{equation}
Its dressed elements are given in Appendix~\ref{app:cardano}, and its closed-form diagonalization by Cardano's solution of the cubic in the Supplemental Material~\cite{supp} (Sec.~S1). The primes distinguish these elements, obtained by folding $\ket{1}$ alone, from those of Eqs.~\eqref{alpha_red} and \eqref{Bxx_red}, obtained by folding both DQ states. For $B^{\Delta}_{zz}<0$ the roles of $\ket{1}$ and $\ket{4}$ are exchanged. The closing of $g_{\mathrm{c}}$ opens a channel between the ZQ and DQ subspaces, and the transfer acquires an additional frequency, that of the near DQ state.

\subsubsection{Regime III: strong bridges or drive, \texorpdfstring{$4\times4$}{4x4} matrix}
\label{sec:regimeIII}

When the bridges are comparable with both gaps $g_{\pm}$, or the drive with the DQ splitting, a condition of Eq.~\eqref{regimeI_cond} fails for both DQ states and neither can be folded in. Equation~\eqref{H_matrix} then admits no reduction. Its four eigenvalues are the roots of a quartic, which Ferrari's solution gives in closed form (Supplemental Material, Sec.~S1). The initial state and the observable are expanded in the corresponding eigenvectors, so that the polarization is a constant plus up to six oscillating terms, one for each pair of levels [Eq.~\eqref{P_lines}]. The ZQ and DQ subspaces mix fully. The transfer is then no longer a two-level exchange at a single flip-flop frequency, and its field profile is no longer the Lorentzian of Regime~I.

The three regimes differ in how many DQ states take part [Fig.~\ref{fig:regimes}(b)]. In Regime~I neither does, and the transfer is a two-level exchange at the flip-flop frequency, corrected by the bridges at second order. In Regime~II the near DQ state joins the ZQ pair and adds its own frequency. In Regime~III all four levels mix. The criterion is applied to each DQ state separately: the $3\times3$ block is used when $\eta>0.25$ for one of them, and the full matrix when it holds for both or when the drive condition fails [Appendix~\ref{app:switching} and Fig.~\ref{fig:regimes}(c)]. Regimes~II and III require hyperfine couplings of order $1$~MHz, comparable with $g_{\pm}$, as for a $^{13}$C close to the P$_1$ center, and representative cases are given in Appendix~\ref{app:regime_cases}. For the parameters of Sec.~\ref{sec:results}, Regime~I applies.
\subsection{Polarization transfer from the optically pumped state}
\label{sec:res_setup}

The observable is the laboratory-frame expectation value of the $^{13}$C spin, which we report as $P(t)$,
\begin{equation}
\langle I_z\rangle(t)=\mathrm{Tr}\big[\rho(t)\,I_z\big],\qquad P(t)\equiv4\langle I_z\rangle(t).
\label{P_def}
\end{equation}
The initial state is the optically pumped NV ground state,
\begin{equation}
\rho(0)=\tfrac14\,\ket{0}\!\bra{0}\otimes\big(\mathbb{1}+\epsilon_{\mathrm{P_1}}S_{2z}\big)\otimes\big(\mathbb{1}+\epsilon_{I}I_z\big),
\label{rho0_results}
\end{equation}
where $\epsilon_{\mathrm{P_1}}$ and $\epsilon_{I}$ are the thermal polarization factors of the P$_1$ and the $^{13}$C. At $51$~mT and room temperature they are of order $10^{-4}$ and $10^{-7}$, and we set both to zero. Half of the pairs then start in the $\Delta$ subspace (through $\ket{0,+\tfrac12}$), and complete transfer of their population difference gives $\langle I_z\rangle=\tfrac12\cdot\tfrac12=\tfrac14$. The factor $4$ in Eq.~\eqref{P_def} expresses the polarization in units of this maximum, so that $|P|=1$ is complete transfer, and all figures and quoted values give $P$. The other half start in the $\Sigma$ subspace and do not polarize the nucleus.

Projected onto the $\Delta$ subspace, where $\ket{0,+\tfrac12}=\ket{-\tfrac12}_{\Delta}$, and rotated into the doubly tilted frame, Eq.~\eqref{rho0_results} and $I_z$ become
\begin{equation}
\widetilde{\rho}(0)=\frac{1}{4}\Big(\tfrac{1}{2}\mathbb{1}-c_{\phi}S_z^{\Delta}+s_{\phi}S_x^{\Delta}\Big),
\qquad
\widetilde{I}_z=c_{\theta}I_z-s_{\theta}I_x .
\label{rho_tilde}
\end{equation}
In $\widetilde{\rho}(0)$, $-c_{\phi}S_z^{\Delta}$ is the pumped population difference along the dressed pseudo-spin axis, which the flip-flop can exchange with the nucleus, and $s_{\phi}S_x^{\Delta}$ is a coherence that precesses at $\omega^{\Delta}_{\mathrm{eff}}$ because the pumped state is not a dressed eigenstate. In $\widetilde{I}_z$, the term $-s_{\theta}I_x$ arises from the tilt of the dressed $^{13}$C axis by the NV pseudo-secular field.

For the optically pumped state, Eq.~\eqref{rho_tilde}, the ZQ block of Regime~I gives
\begin{equation}
\begin{aligned}
P_{\mathrm{ZQ}}(t)&=-c_{\theta}c_{\phi}\;
\frac{\big(B^{\Delta}_{xx}\big)^2}{\big(B^{\Delta}_{xx}\big)^2+4\delta^{2}}\;
\frac{1-\cos\Omega t}{2},
\end{aligned}
\label{P_rabi}
\end{equation}
where $-c_{\theta}c_{\phi}$ is the transferable population read in the laboratory frame and $\delta$ and $\Omega$ are defined in Sec.~\ref{sec:regimeI}. First-order average Hamiltonian theory~\cite{haeberlen1968coherent} is the resonant limit of this result, without the Lorentzian factor, and therefore holds on the matching curves only (Supplemental Material, Sec.~S2).

\section{Role of the individual couplings}
\label{sec:results}

The exact numerics propagate Eq.~\eqref{rho0_results} in the $12$-dimensional laboratory frame, with the dipolar tensor of Eq.~\eqref{Lab_frame_Hamiltonian} truncated to its secular and double-quantum parts and without the pseudo-spin reduction. The closed-form solution is that of Sec.~\ref{sec:coherent}, and the Rabi model is Eq.~\eqref{H_matrix} without the bridges, $B^{\Delta}_{zx}=B^{\Delta}_{xz}=0$. All simulations use $J=0$. Unless stated otherwise, $d_{zz}=0$ (NV--P$_1$ vector at the magic angle) and ``at matching'' means the lower-field root $B_{+}$ of Eq.~\eqref{matching_roots}. The closed-form solution and the exact diagonalization of Eq.~\eqref{H_matrix} reproduce the numerics both at matching and away from it (Supplemental Material, Fig.~S1), so Eq.~\eqref{H_matrix} adds no approximation beyond the rotating-wave approximation and the neglect of $\ket{+1}$. At matching the numerics peak slightly above $|c_{\theta}c_{\phi}|$ because of a fast modulation at $\omega^{I}_{\mathrm{eff}}$ (Sec.~\ref{sec:res_spectrum}).

\subsection{Secular and double-quantum parts of the NV--P\texorpdfstring{$_1$}{1} dipolar coupling}
\label{sec:res_dip}

For $d_{\mathrm{DQ}}=0$ the exact numerics give zero transfer, so neither $d_{zz}$ nor $J$ can move polarization on its own. We treat the two dipolar couplings of Eq.~\eqref{dip_def} in turn.

\subsubsection{The secular coupling \texorpdfstring{$d_{zz}$}{dzz}: a rigid translation in field}
\label{sec:res_dZQ}

Equation~\eqref{H_eff_ZQ} depends on $\Delta=D-\delta_0-2\gamma_eB_0$, $d_{zz}$, and $J$ only through $\Delta+d_{zz}-J$. A change of $d_{zz}-J$ is therefore equivalent to a change of field. The field response is centered at the field $B_{\mathrm{c}}$ at which this combination vanishes and the NV and P$_1$ transitions coincide,
\begin{equation}
B_{\mathrm{c}}\equiv\frac{D+d_{zz}-J-\delta_0}{2\gamma_e}.
\label{dZQ_translation}
\end{equation}
The secular coupling thus translates the response rigidly, by $d_{zz}/2\gamma_e=17.84~\mu$T per MHz, up to the accompanying change of $\omega_{0I}$, which is $57$~Hz for $d_{zz}=0.3$~MHz and negligible against $B^{\Delta}_{xx}$. The two matching fields of Eq.~\eqref{matching_roots} lie symmetrically about $B_{\mathrm{c}}$, the lower one, $B_{+}$, polarizing the nucleus positively and the upper one, $B_{-}$, negatively,
\begin{equation}
B_{\pm}=B_{\mathrm{c}}\mp\frac{1}{2\gamma_e}\sqrt{\big(\omega^{I}_{\mathrm{eff}}\big)^2-2d_{\mathrm{DQ}}^2}.
\label{Bpm_explicit}
\end{equation}
Both move with $B_{\mathrm{c}}$, and every amplitude, width, and rate is unchanged (Supplemental Material, Fig.~S2). Physically, the secular coupling is the static dipolar field of each electron at the other; it shifts the NV transition by an amount depending on the P$_1$ state and so moves the anti-crossing without opening it. The position of the DNP field profile therefore measures $d_{zz}-J$, while its shape is blind to it.

\subsubsection{The double-quantum coupling \texorpdfstring{$d_{\mathrm{DQ}}$}{dDQ}: extent, rate, and field range of the transfer}
\label{sec:res_dDQ}

\begin{figure}[t]
    \centering
    \includegraphics[width=\columnwidth]{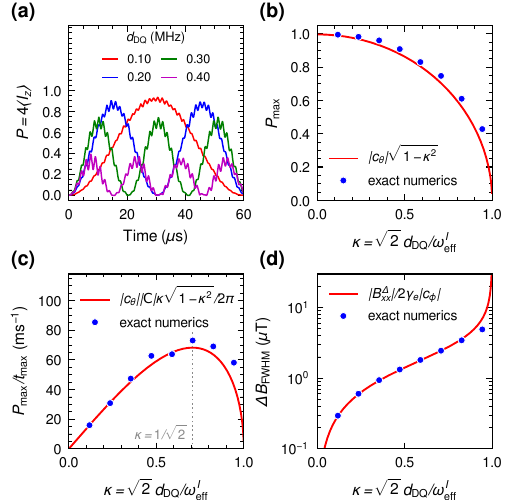}
    \caption{The double-quantum coupling at matching versus $\kappa=\sqrt2\,d_{\mathrm{DQ}}/\omega^{I}_{\mathrm{eff}}$ ($d_{zz}=0$, $A^{\mathrm{NV}}_{zz(x)}=100$~kHz, $A^{\mathrm{P_1}}_{zz(x)}=50$~kHz, $\omega^{I}_{\mathrm{eff}}=0.600$~MHz).
    (a) Exact $P(t)$ at each $B_{+}$. (b) Peak polarization and $|c_{\theta}|\sqrt{1-\kappa^2}$. (c) Rate $P_{\max}/t_{\max}$, maximal at $\kappa=1/\sqrt2$. (d) Width of one matching line in the time-averaged polarization, and $|B^{\Delta}_{xx}|/2\gamma_e|c_{\phi}|$. Points, exact numerics; lines, Eqs.~\eqref{Pmax_tmax} and \eqref{width_split}.}
    \label{fig:dDQ}
\end{figure}

\begin{figure}[t]
    \centering
    \includegraphics[width=\columnwidth]{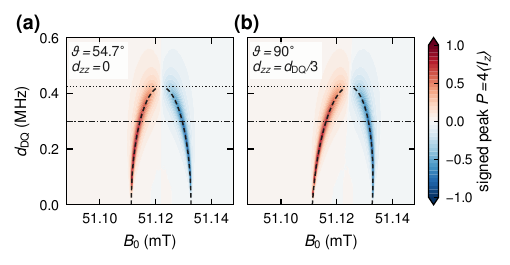}
    \caption{Signed peak polarization over $100~\mu$s versus $B_0$ and $d_{\mathrm{DQ}}$ (exact numerics; $A^{\mathrm{NV}}_{zz(x)}=100$~kHz, $A^{\mathrm{P_1}}_{zz(x)}=50$~kHz). Dashed, matching ellipse [Eq.~\eqref{ellipse}]; dotted, $d^{*}_{\mathrm{DQ}}=\omega^{I}_{\mathrm{eff}}/\sqrt2$; dash-dotted, $d^{\mathrm{opt}}_{\mathrm{DQ}}=\omega^{I}_{\mathrm{eff}}/2$. (a) Magic angle, $d_{zz}=0$: upright. (b) $\vartheta=90^{\circ}$, $d_{zz}=d_{\mathrm{DQ}}/3$: center follows $d_{zz}/2\gamma_e$, ellipse sheared.}
    \label{fig:ellipse}
\end{figure}

At matching, $s_{\phi}=\kappa$ and $c_{\phi}=\pm\sqrt{1-\kappa^{2}}$, with
\begin{equation}
\kappa\equiv\frac{\sqrt2\,d_{\mathrm{DQ}}}{\omega^{I}_{\mathrm{eff}}},
\label{kappa_def}
\end{equation}
and the couplings of Eq.~\eqref{eff_couplings} factorize into dipolar and hyperfine parts,
\begin{equation}
\begin{aligned}
B^{\Delta}_{xx}&=\kappa\,\mathsf{C}, &\qquad B^{\Delta}_{zx}&=-c_{\phi}\,\mathsf{C},\\
B^{\Delta}_{zz}&=c_{\phi}\,\mathsf{C}', &\qquad B^{\Delta}_{xz}&=-\kappa\,\mathsf{C}',\\
\mathsf{C}&\equiv A^{\Delta}_{zz}s_{\theta}-A^{\Delta}_{zx}c_{\theta}, &\qquad
\mathsf{C}'&\equiv A^{\Delta}_{zz}c_{\theta}+A^{\Delta}_{zx}s_{\theta}.
\end{aligned}
\label{couplings_matching}
\end{equation}
Up to a sign, $\mathsf{C}$ and $\mathsf{C}'$ are the components of the hyperfine coupling of the $\Delta$ subspace perpendicular and parallel to the effective nuclear field. $\mathsf{C}$ multiplies the two terms that flip the nucleus, the drive $B^{\Delta}_{xx}$ and the bridge $B^{\Delta}_{zx}$, and $\mathsf{C}'$ the two that do not, $B^{\Delta}_{zz}$ and $B^{\Delta}_{xz}$. Both depend only on the hyperfine couplings and the nuclear tilt $\theta$, while $\kappa$ and $c_{\phi}$ carry the whole NV--P$_1$ dependence.

Everything that $d_{zz}$ leaves unchanged is fixed by $d_{\mathrm{DQ}}$ through $\kappa$, the sine of the electron mixing angle at matching. A matching root exists only for
\begin{equation}
\kappa\leq1\quad\Longleftrightarrow\quad d_{\mathrm{DQ}}\leq d^{*}_{\mathrm{DQ}}\equiv\frac{\omega^{I}_{\mathrm{eff}}}{\sqrt2},
\label{dDQ_star}
\end{equation}
beyond which $\omega^{\Delta}_{\mathrm{eff}}$ exceeds $\omega^{I}_{\mathrm{eff}}$ at every field and no energy-conserving flip-flop exists. At matching, Eqs.~\eqref{couplings_matching}, \eqref{t_max}, and \eqref{P_rabi} give the peak polarization $P_{\max}$, the time $t_{\max}$ of the first maximum, and their ratio,
\begin{equation}
\begin{aligned}
P_{\max}&=|c_{\theta}|\sqrt{1-\kappa^{2}},\qquad
t_{\max}=\frac{2\pi}{\kappa\,|\mathsf{C}|},\\
\frac{P_{\max}}{t_{\max}}&=\frac{|c_{\theta}|\,|\mathsf{C}|}{2\pi}\,\kappa\sqrt{1-\kappa^{2}} .
\end{aligned}
\label{Pmax_tmax}
\end{equation}
The double-quantum coupling thus acts twice, in opposite directions, as the exact buildups of Fig.~\ref{fig:dDQ}(a) show directly. Through $s_{\phi}=\kappa$ it scales the drive, and through $c_{\phi}=\sqrt{1-\kappa^2}$ it sets the projection of the pumped population on the dressed axis [Eq.~\eqref{rho_tilde}]. Neither $P_{\max}$ nor $t_{\max}$ alone defines an optimum, since the transfer is most complete where it is slowest. The polarization delivered per unit time, which is what matters when the transfer time is limited by the electron coherence, is their ratio. It is maximal at
\begin{equation}
\begin{aligned}
&\kappa=\frac{1}{\sqrt2},\qquad
d^{\mathrm{opt}}_{\mathrm{DQ}}=\frac{\omega^{I}_{\mathrm{eff}}}{2},\\
&\Big(\frac{P_{\max}}{t_{\max}}\Big)_{\max}=\frac{|c_{\theta}|\,|\mathsf{C}|}{4\pi},
\end{aligned}
\label{kappa_opt}
\end{equation}
where the pumped population is split equally between the dressed axis and the transverse coherence. Since $\kappa\leq1$, Eq.~\eqref{Pmax_tmax} gives $t_{\max}\geq2\pi/|\mathsf{C}|$ for any dipolar coupling, so the hyperfine couplings alone bound the transfer time from below. The bound is approached only as the transferable polarization $|c_{\theta}|\sqrt{1-\kappa^2}$ vanishes; at the optimum $\kappa=1/\sqrt2$, $t_{\max}=2\sqrt2\,\pi/|\mathsf{C}|$. Near $B_{+}$, $\omega^{\Delta}_{\mathrm{eff}}$ changes by $-2\gamma_ec_{\phi}\,\delta B$, and Eq.~\eqref{P_rabi} falls to half amplitude at $|\delta|=|B^{\Delta}_{xx}|/2$, so the width of one line and, from Eq.~\eqref{Bpm_explicit}, the line separation are
\begin{equation}
\begin{aligned}
\Delta B_{\mathrm{FWHM}}&=\frac{|B^{\Delta}_{xx}|}{2\gamma_e|c_{\phi}|}=\frac{|\mathsf{C}|}{2\gamma_e}\,
\frac{\kappa}{\sqrt{1-\kappa^2}},\\
B_{-}-B_{+}&=\frac{\omega^{I}_{\mathrm{eff}}}{\gamma_e}\sqrt{1-\kappa^{2}} .
\end{aligned}
\label{width_split}
\end{equation}
Small $d_{\mathrm{DQ}}$ gives narrow, well-separated lines, which broaden and merge at $B_{\mathrm{c}}$ as $\kappa\to1$ [Fig.~\ref{fig:dDQ}(d)].

Thus, squaring Eq.~\eqref{matching_roots} gives the matching locus in the plane of field and drive,
\begin{equation}
\Big[2\gamma_e\big(B_0-B_{\mathrm{c}}\big)\Big]^2+2d_{\mathrm{DQ}}^{2}=\big(\omega^{I}_{\mathrm{eff}}\big)^2,
\label{ellipse}
\end{equation}
an ellipse centered at $B_{\mathrm{c}}$ with semi-axes $\omega^{I}_{\mathrm{eff}}/2\gamma_e=10.7~\mu$T and $d^{*}_{\mathrm{DQ}}$. Its low-field half transfers positive polarization and its high-field half negative [Fig.~\ref{fig:ellipse}(a)]. The secular coupling slides its center, so for a fixed orientation, where $d_{zz}$ is proportional to $d_{\mathrm{DQ}}$, the ellipse is sheared [Fig.~\ref{fig:ellipse}(b)].

Figure~\ref{fig:dDQ} tests these predictions against exact numerics for $A^{\mathrm{NV}}_{zz}=A^{\mathrm{NV}}_{zx}=100$~kHz and $A^{\mathrm{P_1}}_{zz}=A^{\mathrm{P_1}}_{zx}=50$~kHz. For these couplings Eq.~\eqref{omega_eff} gives $\omega^{I}_{\mathrm{eff}}=0.600$~MHz and $|c_{\theta}|=0.9965$, and Eq.~\eqref{couplings_matching} gives $|\mathsf{C}|/2\pi=137.0$~kHz. Matching therefore exists up to $d^{*}_{\mathrm{DQ}}=0.424$~MHz [Eq.~\eqref{dDQ_star}], and the rate should peak at $d^{\mathrm{opt}}_{\mathrm{DQ}}=0.300$~MHz [Eq.~\eqref{kappa_opt}]. The buildups of Fig.~\ref{fig:dDQ}(a) show the trade-off, the exchange becoming faster and less complete as $d_{\mathrm{DQ}}$ grows. From $d_{\mathrm{DQ}}=0.05$ to $0.40$~MHz ($\kappa=0.12$ to $0.94$), $t_{\max}=2\pi/\kappa|\mathsf{C}|$ falls from $62.0$ to $7.7~\mu$s, against $62.4$ to $7.4~\mu$s in the numerics (Supplemental Material, Table~S1). The peak polarization follows $|c_{\theta}|\sqrt{1-\kappa^2}$ [Fig.~\ref{fig:dDQ}(b)], slightly exceeded by the numerics because of the fast modulation, and the rate peaks at $\kappa\simeq0.71$, as predicted [Fig.~\ref{fig:dDQ}(c)]. The widths follow Eq.~\eqref{width_split} up to $\kappa\simeq0.7$ [Fig.~\ref{fig:dDQ}(d)]; beyond $\kappa\simeq0.8$ the linear expansion of $\omega^{\Delta}_{\mathrm{eff}}$ fails near the apex of the matching ellipse and the formula overestimates the width.

\subsubsection{Asymmetric ensemble profile and efficient separations}
\label{sec:res_ellipse}
\label{sec:res_geometry}

\begin{figure}[t]
    \centering
    \includegraphics[width=\columnwidth]{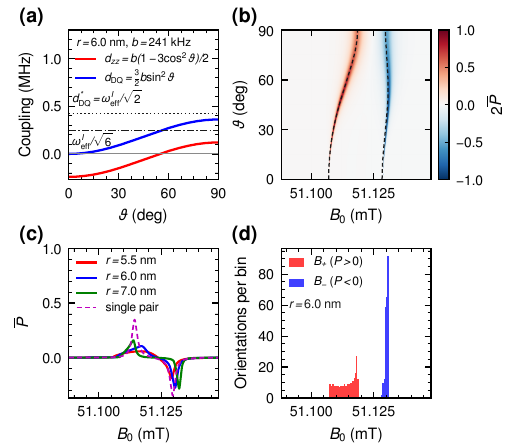}
    \caption{Geometry of the NV--P$_1$ pair (exact numerics; $A^{\mathrm{NV}}_{zz(x)}=100$~kHz, $A^{\mathrm{P_1}}_{zz(x)}=50$~kHz). (a) $d_{zz}(\vartheta)$ and $d_{\mathrm{DQ}}(\vartheta)$ at $r=6.0$~nm. (b) Twice the time-averaged polarization versus $B_0$ and $\vartheta$; dashed, $B_{\pm}(\vartheta)$ [Eq.~\eqref{B_of_u}]; $B_{-}$ is stationary at $d_{\mathrm{DQ}}=\omega^{I}_{\mathrm{eff}}/\sqrt6$ [Eq.~\eqref{caustic}]. (c) Orientational ensemble ($\cos\vartheta$ uniform) at $r=5.5$, $6.0$, and $7.0$~nm, and a single pair at $d_{\mathrm{DQ}}=0.30$~MHz, $d_{zz}=0$. (d) Histogram of matching fields over orientations at $r=6.0$~nm.}
    \label{fig:geometry}
\end{figure}

For a real pair the two couplings are not independent. Both derive from one dipolar constant $b$ and one angle $\vartheta$ between the NV--P$_1$ vector and the field, with $d_{\mathrm{DQ}}-d_{zz}=b$ [Eq.~\eqref{dip_def} and Fig.~\ref{fig:geometry}(a)]. As the orientation varies, $d_{zz}$ moves the center of the profile and $d_{\mathrm{DQ}}$ changes the separation of the two lines, and the two movements are correlated. With $u=\cos\vartheta$ the matching fields are
\begin{equation}
\begin{aligned}
B_{\mp}(u)=\frac{1}{2\gamma_e}\Big[&D-\delta_0+\tfrac{b}{2}\big(1-3u^2\big)\\
&\pm\sqrt{\big(\omega^{I}_{\mathrm{eff}}\big)^2
-\tfrac{9b^2}{2}\big(1-u^2\big)^2}\,\Big].
\end{aligned}
\label{B_of_u}
\end{equation}
Along $B_{+}$ the two movements add. Along $B_{-}$ they cancel, $dB_{-}/du=0$, when
\begin{equation}
d_{\mathrm{DQ}}=\frac{\omega^{I}_{\mathrm{eff}}}{\sqrt6}\quad\Big(\kappa=\tfrac{1}{\sqrt3}\Big),
\label{caustic}
\end{equation}
so that a range of orientations matches at nearly the same field, forming a caustic [Fig.~\ref{fig:geometry}(b)]. It exists for $b\geq2\omega^{I}_{\mathrm{eff}}/3\sqrt6=0.163$~MHz, that is, $r\leq6.8$~nm, and the focused line is the high-field one, fixed by the sign of $b$.

An orientational ensemble therefore has an asymmetric field profile. At $r=6.0$~nm ($b=241$~kHz), $B_{-}$ spreads by only $2.4~\mu$T over all orientations, against $11.5~\mu$T for $B_{+}$ [Fig.~\ref{fig:geometry}(d)]. The high-field lobe reaches $\overline{P}=-0.276$ and the low-field lobe is smeared to $+0.106$, while their integrated areas remain equal and opposite [Fig.~\ref{fig:geometry}(c)]. The asymmetry persists at $r=7.0$~nm and weakens at $5.5$~nm. The secular coupling, harmless for a single pair, thus broadens an ensemble inhomogeneously, and through its correlation with $d_{\mathrm{DQ}}$ it sharpens one line and smears the other.

The same link selects the separation. With $b=52.0$~MHz~nm$^3/r^3$ and $\omega^{I}_{\mathrm{eff}}=0.600$~MHz, every orientation has a matching field for $r\geq5.7$~nm, and the optimum $d_{\mathrm{DQ}}=\omega^{I}_{\mathrm{eff}}/2$ is reached at $\vartheta=90^{\circ}$ for $r\approx6.4$~nm. Closer pairs match only in a narrow cone about $\mathbf{B}_0$, and their lines lie far from the anti-crossing, whereas more distant pairs are weakly coupled and transfer slowly (Supplemental Material, Sec.~S5 and Table~S2). The efficient pairs therefore lie in a shell of a few nanometers around $r\approx6$~nm.

\subsection{Hyperfine couplings: the drive and its side effects}
\label{sec:res_hf}
\label{sec:res_NV}
\label{sec:res_P1}
\label{sec:res_maps}

The hyperfine couplings enter the transfer through $\mathsf{C}$ [Eq.~\eqref{couplings_matching}]. To leading order in $s_{\theta}$, $\mathsf{C}\simeq A^{\Delta}_{zx}=-(A^{\mathrm{NV}}_{zx}+A^{\mathrm{P_1}}_{zx})$, so the drive is the pseudo-secular hyperfine field summed over both electrons (Sec.~\ref{sec:pseudospin}), and without a pseudo-secular component no transfer occurs~\cite{hovav2010theoretical,hovav2012theoretical,henstra2008theory}. We write $A^{\mathrm{NV}}\equiv A^{\mathrm{NV}}_{zz}=A^{\mathrm{NV}}_{zx}$ and $A^{\mathrm{P_1}}\equiv A^{\mathrm{P_1}}_{zz}=A^{\mathrm{P_1}}_{zx}$, and take $d_{\mathrm{DQ}}=0.33$~MHz.

$A^{\mathrm{P_1}}$ enters only $\mathsf{C}$ and $\mathsf{C}'$. It therefore shortens $t_{\max}=2\pi/\kappa|\mathsf{C}|$ [Eq.~\eqref{Pmax_tmax}] without moving the matching fields or changing $\kappa$ and the transferable population. For $A^{\mathrm{P_1}}=0$, $25$, $50$, and $75$~kHz at $A^{\mathrm{NV}}=100$~kHz, $|\mathsf{C}|$ grows in the ratio $100:125:150:175$ of $A^{\mathrm{NV}}+A^{\mathrm{P_1}}$, and $t_{\max}$ falls from $14.1$ to $8.0~\mu$s. The exact buildups confirm this (Supplemental Material, Fig.~S3). All share $B_{\pm}=51.1152$ and $51.1287$~mT and a peak of $0.66$.

$A^{\mathrm{NV}}$ also enters $\omega^{I}_{\mathrm{eff}}$ and the tilt $s_{\theta}$ [Eq.~\eqref{omega_eff}], and so changes $\kappa$ and the matching fields as well. Stepping it through $100$, $150$, $200$, and $250$~kHz at $A^{\mathrm{P_1}}=50$~kHz, each at its own matching field, lowers $\kappa$ from $0.7785$ to $0.6824$. The exact peak polarization rises from $0.667$ to $0.773$, following $\sqrt{1-\kappa^2}$, and the first maximum advances from $8.8$ to $5.8~\mu$s (Supplemental Material, Fig.~S4), against $9.4$ to $6.1~\mu$s from Eq.~\eqref{Pmax_tmax}. The gain in rate is less than proportional to $A^{\mathrm{NV}}+A^{\mathrm{P_1}}$, because the fall of $\kappa$ partly offsets the growth of $|\mathsf{C}|$.

Field maps of the peak polarization against the pseudo-secular components (Supplemental Material, Fig.~S5) show the two matching lines of opposite sign and the quench where that component vanishes and $\mathsf{C}=0$.

Regimes~II and III appear only in a small region of the dipolar map [Fig.~\ref{fig:ellipse}], near $B_{\mathrm{c}}$ at small $d_{\mathrm{DQ}}$, where $\omega^{\Delta}_{\mathrm{eff}}\to0$ brings each DQ state into degeneracy with a ZQ state [Eq.~\eqref{alphas}].

\subsection{Fourier spectrum of the polarization buildup}
\label{sec:res_spectrum}

\begin{figure}[t]
    \centering
    \includegraphics[width=\columnwidth]{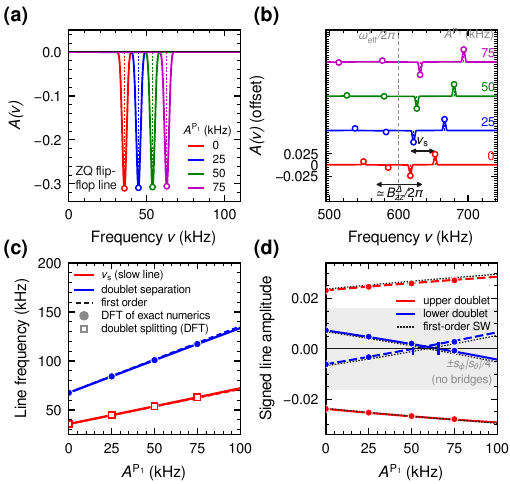}
    \caption{Fourier analysis of the P$_1$ hyperfine sweep ($A^{\mathrm{P_1}}\equiv A^{\mathrm{P_1}}_{zz(x)}$; $A^{\mathrm{NV}}_{zz(x)}=100$~kHz, $d_{\mathrm{DQ}}=0.33$~MHz, $d_{zz}=0$, $B_{+}=51.1152$~mT). Lines, transform of the exact numerics; circles, closed-form line spectrum.
    (a) ZQ flip-flop line for $A^{\mathrm{P_1}}=0$, $25$, $50$, and $75$~kHz.
    (b) Nuclear doublets around $\omega^{I}_{\mathrm{eff}}/2\pi$ (dashed), offset vertically, with the splitting $\nu_{\mathrm{s}}$ and the center separation $\simeq B^{\Delta}_{zz}/2\pi$ marked for $A^{\mathrm{P_1}}=0$.
    (c) Flip-flop frequency and center separation versus $A^{\mathrm{P_1}}$, with their first-order values (dashed).
    (d) Signed amplitudes of the four fast lines (solid and dashed, the two members of each doublet), with Eq.~\eqref{FT_amplitudes} (dotted) and the value without bridges, $\pm s_{\phi}|s_{\theta}|/4$ (shaded).}
    \label{fig:P1}
\end{figure}

The slow exchange carries a fast modulation near $\omega^{I}_{\mathrm{eff}}$, of period $2\pi/\omega^{I}_{\mathrm{eff}}\approx1.7~\mu$s, which is visible in Fig.~\ref{fig:dDQ}(a) and whose depth grows with $A^{\mathrm{NV}}$. It originates in Eq.~\eqref{rho_tilde}, where $s_{\phi}S_x^{\Delta}$ and $-s_{\theta}I_x$ connect the ZQ and DQ states, so that once the flip-flop mixes $\ket{2}$ and $\ket{3}$ the signal acquires components at the ZQ--DQ Bohr frequencies. In the time domain the slow exchange, the modulation, and the effect of the bridges are superposed, so we Fourier analyze the buildups.

Every description that diagonalizes Eq.~\eqref{H_matrix}, exactly or after the van Vleck folding of Sec.~\ref{sec:coherent}, gives the polarization as a finite sum of cosines,
\begin{equation}
P(t)=P_0+\sum_{a<b}a_{ab}\cos(2\pi\nu_{ab}t),\qquad \nu_{ab}=\frac{|E_a-E_b|}{2\pi},
\label{P_lines}
\end{equation}
where $E_a$ ($a=1,\dots,4$) are the eigenvalues, $P_0$ is the time-averaged polarization, and each $a_{ab}$ is the signed amplitude of one coherence, nonzero only when both the initial state and the observable connect eigenstates $a$ and $b$. The spectrum thus has at most six lines and a constant. To read the amplitudes off the simulated buildups we use a one-sided, apodized, absorption-mode transform $A(\nu)$, in which each peak height equals the signed amplitude $a_{ab}$ [Supplemental Material, Eq.~(S10)]. The line width is set by the record length and the window alone, and is $3.34$~kHz for $T=400~\mu$s sampled every $20$~ns.

At matching, to first order in the bridges, $\ket{1}$ and $\ket{4}$ keep their energies $\alpha_{1,4}=\pm\omega+B^{\Delta}_{zz}/4$ [Eq.~\eqref{alphas_match}], and the ZQ pair splits into $E_{\pm}=\tfrac14(-B^{\Delta}_{zz}\pm|B^{\Delta}_{xx}|)$ [Eq.~\eqref{E_pm}]. The Bohr frequencies fall into three groups,
\begin{equation}
\begin{aligned}
\nu_{\mathrm{s}}&=\frac{|B^{\Delta}_{xx}|}{4\pi} &&\text{(ZQ flip-flop)},\\
\nu^{\pm}_{\mathrm{u}}&=\frac{\omega}{2\pi}+\frac{B^{\Delta}_{zz}}{4\pi}\pm\frac{\nu_{\mathrm{s}}}{2} &&\text{(upper doublet)},\\
\nu^{\pm}_{\mathrm{l}}&=\frac{\omega}{2\pi}-\frac{B^{\Delta}_{zz}}{4\pi}\pm\frac{\nu_{\mathrm{s}}}{2} &&\text{(lower doublet)},
\end{aligned}
\label{FT_positions}
\end{equation}
plus the DQ line at $\omega/\pi$ between $\ket{1}$ and $\ket{4}$. The flip-flop line and the two doublets are shown in Figs.~\ref{fig:P1}(a) and \ref{fig:P1}(b). The two doublets are the nuclear frequencies of the two electron configurations of the $\Delta$ subspace, $\ket{0,+\tfrac12}$ and $\ket{-1,-\tfrac12}$, as in electron spin echo envelope modulation~\cite{mims1972envelope,schweiger2001principles}, with centers at $\omega\pm B^{\Delta}_{zz}/2$. The separation of the doublet centers therefore measures $B^{\Delta}_{zz}/2\pi$, a coupling with no first-order effect on the buildup at matching. The flip-flop splits each doublet by $\nu_{\mathrm{s}}=1/2t_{\max}$ [Eq.~\eqref{t_max}], the frequency-domain form of the oscillation of a matched polarization transfer~\cite{muller1974transient,can2015time}. At second order the bridges dress the ZQ block [Eqs.~\eqref{alpha_red} and \eqref{Bxx_red}], so that $\nu_{\mathrm{s}}=\tfrac{1}{4\pi}\sqrt{4(\alpha^{\mathrm{dr}}_2-\alpha^{\mathrm{dr}}_3)^2+(B^{\Delta,\mathrm{dr}}_{xx})^2}$, and shift $\alpha_1$ and $\alpha_4$ (Supplemental Material, Sec.~S9).

Without bridges, $\ket{1}$ and $\ket{4}$ are eigenstates and the ZQ eigenstates are $(\ket{2}\pm\ket{3})/\sqrt2$. Each fast line then receives $|a|=s_{\phi}|s_{\theta}|/4$ with alternating signs, and the slow line $a_{\mathrm{s}}=c_{\theta}c_{\phi}/2$. The bridges enter through the Schrieffer--Wolff rotation of $\widetilde{\rho}(0)$ and $\widetilde{I}_z$, whose generator has elements $B^{\Delta}_{zx}/4g_{\pm}$ and $B^{\Delta}_{xz}/4g_{\pm}$. It creates new coherences at first order, giving
\begin{equation}
\begin{aligned}
|a_{\mathrm{u}}|&=\Big|\frac{s_{\phi}}{2}+\frac{c_{\phi}B^{\Delta}_{xz}}{4g_{+}}\Big|\,\Big|\frac{s_{\theta}}{2}+\frac{c_{\theta}B^{\Delta}_{zx}}{4g_{+}}\Big|,\\
|a_{\mathrm{l}}|&=\Big|\frac{s_{\phi}}{2}-\frac{c_{\phi}B^{\Delta}_{xz}}{4g_{-}}\Big|\,\Big|\frac{s_{\theta}}{2}-\frac{c_{\theta}B^{\Delta}_{zx}}{4g_{-}}\Big|,
\end{aligned}
\label{FT_amplitudes}
\end{equation}
for both members of the upper (u) and lower (l) doublet. The second factor carries the physics. $s_{\theta}/2$ is the tilt of the nuclear axis by the NV pseudo-secular field~\cite{mims1972amplitudes}, and $c_{\theta}B^{\Delta}_{zx}/4g_{\pm}=\mp c_{\theta}c_{\phi}\mathsf{C}/4g_{\pm}$ is an additional tilt from the bridge admixing DQ states into the ZQ pair. The two tilts add in the upper doublet and subtract in the lower, which vanishes when
\begin{equation}
\frac{|s_{\theta}|}{2}=\frac{|c_{\theta}|\,c_{\phi}\,|\mathsf{C}|}{4g_{-}}.
\label{FT_zero}
\end{equation}
Since $|\mathsf{C}|\propto A^{\mathrm{NV}}+A^{\mathrm{P_1}}$ while $s_{\theta}$ depends on $A^{\mathrm{NV}}$ alone, this defines a critical P$_1$ coupling [Fig.~\ref{fig:P1}(d)].

Figure~\ref{fig:P1} shows the transform of the exact numerics for the P$_1$ sweep of Sec.~\ref{sec:res_hf}, extended to $T=400~\mu$s. Since $\omega$, $\kappa$, $c_{\phi}$, and $s_{\theta}$ stay fixed in this sweep, every change in the spectrum isolates the summed hyperfine field. The transform contains the six lines of Eq.~\eqref{P_lines} and nothing else above $5\times10^{-4}$, and the closed forms reproduce their frequencies within $0.085$~kHz and their signed amplitudes within $3.7\times10^{-4}$.

The flip-flop line [Fig.~\ref{fig:P1}(a)] moves from $\nu_{\mathrm{s}}=35.7$ to $62.9$~kHz as $A^{\mathrm{P_1}}$ goes from $0$ to $75$~kHz, in the ratio $100:125:150:175$ of $A^{\mathrm{NV}}+A^{\mathrm{P_1}}$ to within $1\%$, which is the frequency-domain statement that $B^{\Delta}_{xx}$ scales with the summed field. The first-order value $|B^{\Delta}_{xx}|/4\pi=1/2t_{\max}$, $35.5$ to $62.2$~kHz for the transfer times of Sec.~\ref{sec:res_hf}, lies $0.12$--$0.66$~kHz below the lines, whereas the van Vleck expression [Eqs.~\eqref{alpha_red} and \eqref{Bxx_red}] reproduces all four to $0.001$~kHz [Fig.~\ref{fig:P1}(c) and Supplemental Material, Sec.~S9]. The two doublets [Fig.~\ref{fig:P1}(b)] are each split by $\nu_{\mathrm{s}}$, and their centers are $67.53$~kHz apart at $A^{\mathrm{P_1}}=0$ and $117.28$~kHz apart at $75$~kHz, against $B^{\Delta}_{zz}/2\pi=c_{\phi}\mathsf{C}'/2\pi=67.78$ and $118.61$~kHz [Fig.~\ref{fig:P1}(c)].

The amplitudes [Fig.~\ref{fig:P1}(d)] carry the clearest signature of the bridges. Without bridges all four fast lines would have $|a|=s_{\phi}|s_{\theta}|/4=0.0162$. Instead the upper doublet is stronger and the lower weaker, and with growing $A^{\mathrm{P_1}}$ the lower doublet passes through zero and reverses sign. Equation~\eqref{FT_amplitudes} gives the mean doublet amplitudes to within $5\times10^{-4}$, and Eq.~\eqref{FT_zero} places the extinction at $A^{\mathrm{P_1}}=59.3$~kHz; the two members cross zero on either side, at $51.0$ and $65.7$~kHz, because the second-order ZQ detuning, Eq.~\eqref{ZQ_splitting}, slightly unbalances the two ZQ eigenstates.

The NV sweep shows the same six lines (Supplemental Material, Sec.~S10 and Fig.~S6). There the lower doublet does not vanish but stays at $12$--$15\%$ of its no-bridge value.

In the time domain the bridges appear only as a $4\times10^{-2}$ difference between the Rabi model and the exact trace (Supplemental Material, Fig.~S1), and $B^{\Delta}_{zz}$ not at all at matching. In the spectrum each coupling has its own observable [Eqs.~\eqref{FT_positions} and \eqref{FT_amplitudes}].

Experimentally, $P(t)$ can be recorded point by point with pulsed optically detected magnetic resonance (ODMR) of a single NV center in three steps: (i) optical pumping at $B_\pm$, (ii) free evolution of the cluster for a variable time $t$, and (iii) after switching the field away from $B_\pm$, readout of the $^{13}$C state by a nuclear-spin-selective microwave $\pi$ pulse on the NV $\lvert 0\rangle\leftrightarrow\lvert{-1}\rangle$ transition followed by optical readout~\cite{childress2006coherent}, with the $^{13}$C reset between shots. Fourier transforming this record with Eq.~(S10) yields the line spectrum of Eq.~\eqref{P_lines}, provided that the NV dephasing time satisfies $T_2^{*} \gtrsim 2\pi/A^{\mathrm{NV}}_{zz}$ ($\approx 10\,\mu\mathrm{s}$ for $A^{\mathrm{NV}}_{zz} = 100\,\mathrm{kHz}$), so that the hyperfine-split ODMR lines are resolved. The $400~\mu$s record used here is a theoretical device. In practice the electron coherence time sets the line width to $\simeq1/\pi T_2$, so the doublets, split by $\nu_{\mathrm{s}}=36$--$63$~kHz, stay resolved for $T_2\gtrsim30~\mu$s. At shorter $T_2$ the doublets merge and only the flip-flop line survives.

\section{Discussion}
\label{sec:discussion}

The calculations use the case-1, $m_I=0$ species, one twelfth of the P$_1$ population. Each of the other five species enters the cluster only as a P$_1$ Zeeman offset $\delta_m$ (Appendix~\ref{app:P1N}, Table~\ref{tab:P1_cases}, Fig.~\ref{fig:P1_map}), a secular term like $d_{zz}$, so the results of Sec.~\ref{sec:res_dip} carry over with $d_{zz}-J\to d_{zz}-J-\delta_m$. The anti-crossing therefore splits into six matching doublets between $49.12$ and $53.21$~mT, weighted $3{:}1$ in favor of case~2. None is centered at $D/2\gamma_e$, and their shapes change only through the local $\omega^{I}_{\mathrm{eff}}$.

For any of these species, efficient $^{13}$C hyperpolarization through this channel requires four conditions. First, the field must sit on a matching line, $B_{\pm}$ of Eq.~\eqref{Bpm_explicit}, and not at $D/2\gamma_e$ or $(D-\delta_0)/2\gamma_e$. Second, $d_{\mathrm{DQ}}$ should be close to $\omega^{I}_{\mathrm{eff}}/2$ and must stay below $\omega^{I}_{\mathrm{eff}}/\sqrt2$, which for random orientations means separations near $6$~nm. Third, the pseudo-secular hyperfine couplings at both electrons should be large, with parallel transverse components ($\psi\simeq0$), because they alone set the bound $t_{\max}\geq2\pi/|\mathsf{C}|$, which must lie below $T_2$. Fourth, in an ensemble the high-field, negative line is the sharper one, and its position measures $d_{zz}-J$.

The model has a single $^{13}$C and no relaxation or spectral diffusion. The orientational ensemble assumes a fixed separation. A distribution of separations adds a distribution of $b$, and hence of line positions and widths, but enters Eq.~\eqref{H_matrix} only through its parameters. Three corrections shift the absolute fields without changing this picture. The measured $g$-factors, $g_1=2.0029$ for the NV along its axis~\cite{felton2009hyperfine} and $g_2=2.0024$ for the P$_1$~\cite{smith1959electron,loubser1978electron}, enter only through $\bar{\gamma}=(\gamma_1+\gamma_2)/2$. They move every field in this paper by $-8.4$~$\mu$T and change field differences and line widths by less than $0.01$~$\mu$T. The anti-crossing moves by $1/2\gamma_e=17.8$~$\mu$T per MHz of $D$, that is, by $-1.32$~$\mu$T/K through $dD/dT=-74.2$~kHz/K~\cite{acosta2010temperature}. A misalignment $\alpha$ of $\mathbf{B}_0$ from the NV axis mixes the NV sublevels through the transverse Zeeman term and raises both matching fields by about $13~\mu\mathrm{T}\,(\alpha/1^{\circ})^2$, comparable with their separation at $\alpha\approx1^{\circ}$, so locating the matching fields requires alignment well below a degree. Finally, the excited-state level anti-crossing of the NV, also near $51$~mT~\cite{jacques2009dynamic}, adds a polarization pathway during optical pumping that the ground-state model does not include.

\section{Conclusion}
\label{sec:conclusion}

We have analyzed the transfer of polarization from an optically pumped NV center to a $^{13}$C nucleus through a dipolar-coupled P$_1$ center at their level anti-crossing near $51$~mT. The three-spin problem reduces to a $4\times4$ effective Hamiltonian whose closed-form solutions reproduce exact simulations. The secular part of the NV--P$_1$ dipolar coupling acts as a detuning, indistinguishable from exchange, and only shifts the two matching fields together. The double-quantum part alone drives the transfer, and its ratio $\kappa$ to the effective nuclear Larmor frequency fixes the existence of matching, the separation of the matching fields, the extent and rate of the transfer, and the width of the matching lines, with the rate maximal at $d_{\mathrm{DQ}}=\omega^{I}_{\mathrm{eff}}/2$. Both parts derive from one dipolar tensor and vary together with orientation, so in an orientational ensemble at a given separation their effects on the matching fields largely compensate for the high-field line and add for the low-field one, which sharpens the former and smears the latter. The pseudo-secular hyperfine couplings of the two electrons add as vectors in the drive and alone bound the transfer time, and the Fourier spectrum of the buildup separates each coupling into its own line. Although written for the NV--P$_1$ pair, the theory uses only the spin and the axial zero-field splitting of the NV center, so it applies to any spin-1 and spin-$1/2$ electron pair coupled to a spin-$1/2$ nucleus near the corresponding level anti-crossing. These results give conditions for optimizing cross-effect DNP in clustered diamond defects and for interpreting the field profiles of NV--P$_1$ hyperpolarization experiments under ambient conditions.

\begin{acknowledgments}
S.K.J. acknowledges support from the Institute of Eminence grant of the Indian Institute of Science (IE/CARE-21-0330 and IE/RERE-21-0569). S.K.D. acknowledges a research fellowship from the Indian Institute of Science.
\end{acknowledgments}

\section*{Data Availability}

The data and simulation code that support the findings of this article are available from the authors upon reasonable request.

\clearpage
\begin{figure*}[tp]
    \centering
    \includegraphics[width=\textwidth]{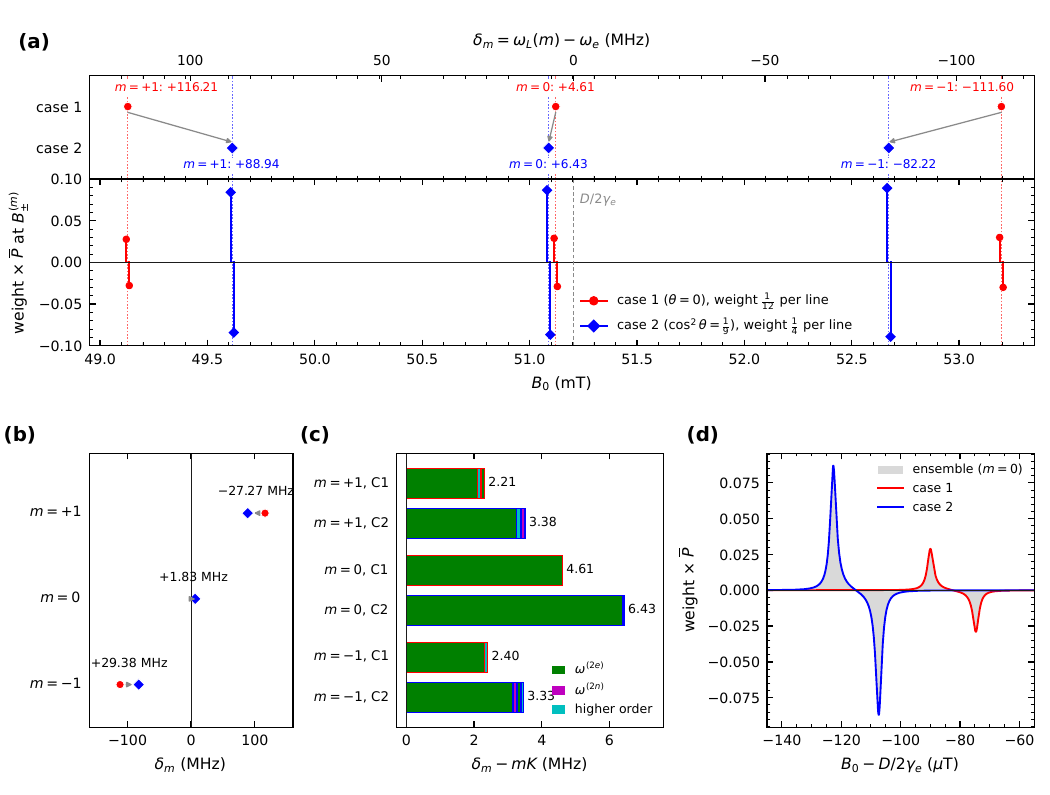}
    \caption{The three effective P$_1$ spins of case 1 (red circles) and case 2 (blue diamonds) and their matching fields.
    (a) Nomogram: top strip, $\delta_m$ (upper scale), arrows from case 1 to case 2; main panel, matching doublets $B^{(m)}_{\pm}$ [Eq.~\eqref{P1N_matching}] on the field scale, stems showing population weight times time-averaged polarization (positive at $B^{(m)}_{+}$, negative at $B^{(m)}_{-}$). Scales tied by $B_0=(D-\delta_m)/2\gamma_e$; dashed, $D/2\gamma_e$.
    (b) Change of $\delta_m$ from case 1 to case 2.
    (c) Shift beyond first order, $\delta_m-mK$, split into $\omega^{(2e)}$, $\omega^{(2n)}$, and higher orders.
    (d) The $m=0$ cluster: weighted time-averaged polarization of both cases and their sum (exact numerics). Couplings as in Table~\ref{tab:P1_cases}.}
    \label{fig:P1_map}
\end{figure*}

\begin{table*}[tp]
\caption{The three effective P$_1$ spins of case 1 (C1, $\theta=0$) and case 2 (C2, $\cos^2\theta=\tfrac19$). Upper block: effective Larmor frequency at $51.2$~mT ($\omega_e=1434.88$~MHz) and its decomposition. Lower block: matching fields [Eq.~\eqref{P1N_matching}] and transfer parameters at $B^{(m)}_{+}$ for $A^{\mathrm{NV}}_{zz(x)}=100$~kHz, $A^{\mathrm{P_1}}_{zz(x)}=50$~kHz, $d_{\mathrm{DQ}}=0.30$~MHz, $d_{zz}=J=0$ (exact numerics; $\overline{P}$, time-averaged polarization of one species). Frequencies are $\omega/2\pi$.}
\label{tab:P1_cases}
\begin{ruledtabular}
\begin{tabular}{lcccccc}
 & \multicolumn{2}{c}{$m=+1$} & \multicolumn{2}{c}{$m=0$} & \multicolumn{2}{c}{$m=-1$} \\
\cline{2-3}\cline{4-5}\cline{6-7}
 & C1 & C2 & C1 & C2 & C1 & C2 \\
\hline
$mK$ (MHz)                                   & $+114.00$ & $+85.55$ & $0$ & $0$ & $-114.00$ & $-85.55$ \\
$\omega^{(2e)}(m)$ (MHz)                     & $2.303$ & $3.388$ & $4.606$ & $6.393$ & $2.303$ & $3.388$ \\
$\omega^{(2n)}(m)$ (MHz)                     & $0$ & $+0.116$ & $0$ & $+0.003$ & $0$ & $-0.119$ \\
Higher order (MHz)                           & $-0.097$ & $-0.122$ & $0$ & $+0.037$ & $+0.098$ & $+0.065$ \\
\hline
$\delta_m=\omega_L(m)-\omega_e$ (MHz)        & $\mathbf{+116.21}$ & $\mathbf{+88.94}$ & $\mathbf{+4.61}$ & $\mathbf{+6.43}$ & $\mathbf{-111.60}$ & $\mathbf{-82.22}$ \\
Change C1$\to$C2 (MHz)                       & \multicolumn{2}{c}{$-27.27$} & \multicolumn{2}{c}{$+1.83$} & \multicolumn{2}{c}{$+29.38$} \\
\hline
$B^{(m)}_{\mathrm{c}}$ (mT)                  & $49.1294$ & $49.6158$ & $51.1220$ & $51.0893$ & $53.1970$ & $52.6729$ \\
Change C1$\to$C2 ($\mu$T)                    & \multicolumn{2}{c}{$+486.3$} & \multicolumn{2}{c}{$-32.7$} & \multicolumn{2}{c}{$-524.1$} \\
$B^{(m)}_{+}$ (mT)                           & 49.1224 & 49.6086 & 51.1144 & 51.0817 & 53.1889 & 52.6649 \\
$B^{(m)}_{-}$ (mT)                           & 49.1365 & 49.6229 & 51.1295 & 51.0968 & 53.2051 & 52.6809 \\
$\omega^{I}_{\mathrm{eff}}$ at the line (MHz) & $0.578$ & $0.583$ & $0.599$ & $0.599$ & $0.622$ & $0.616$ \\
$\kappa$                                     & $0.734$ & $0.727$ & $0.708$ & $0.708$ & $0.683$ & $0.689$ \\
$\Delta B_{\mathrm{FWHM}}$ ($\mu$T)          & $2.63$ & $2.58$ & $2.45$ & $2.45$ & $2.29$ & $2.33$ \\
$|\overline{P}|$ at $B^{(m)}_{\pm}$          & $0.333$ & $0.336$ & $0.347$ & $0.346$ & $0.359$ & $0.356$ \\
Weight per line                              & $\tfrac{1}{12}$ & $\tfrac14$ & $\tfrac{1}{12}$ & $\tfrac14$ & $\tfrac{1}{12}$ & $\tfrac14$ \\
\end{tabular}
\end{ruledtabular}
\end{table*}

\appendix

\section{Effective Larmor frequencies of the P\texorpdfstring{$_1$}{1} electron coupled to its \texorpdfstring{$^{14}$}{14}N nucleus}
\label{app:P1N}

The unpaired electron of the P$_1$ center occupies an antibonding orbital along one of the four $\langle111\rangle$ C--N bonds, elongated by a Jahn--Teller distortion~\cite{ammerlaan1981reorientation, loubser1978electron}, and its hyperfine coupling to the $^{14}$N nucleus ($I=1$) is axial about this JT axis. The center is therefore equivalent to three distinguishable electron spins, one per nuclear projection $m=+1,0,-1$. We give their Larmor frequencies at $B_0=51.2$~mT and derive them in the Supplemental Material (Sec.~S11); the main text uses the case-1, $m_I=0$ species, $\delta_0=4.61$~MHz. Energies are in MHz ($h=1$), with $g=2.00232$ (as in Sec.~\ref{sec:theory}), $A_{\parallel}=114.0$~MHz, $A_{\perp}=81.3$~MHz~\cite{loubser1978electron}, $P=-3.97$~MHz~\cite{cox1994endor}, and $\gamma_n=3.077$~kHz/mT, giving $\omega_e=1434.88$~MHz and $\omega_n=0.158$~MHz. All final values agree with exact diagonalization of the $6\times6$ Hamiltonian.

With $\mathbf{B}_0\parallel\hat{\mathbf{z}}$ and the JT axis along $\hat{\mathbf{u}}$,
\begin{equation}
\begin{aligned}
H&=\omega_eS_z-\omega_nI_z+\mathbf{S}\cdot\mathsf{A}\cdot\mathbf{I}+P\Big[(\hat{\mathbf{u}}\cdot\mathbf{I})^2-\tfrac23\Big],\\
\mathsf{A}&=A_{\perp}\mathbb{1}+(A_{\parallel}-A_{\perp})\,\hat{\mathbf{u}}\hat{\mathbf{u}}^{\mathsf{T}}.
\end{aligned}
\label{E_H}
\end{equation}
Since $\omega_e\simeq1435\gg A\sim10^2\gg|P|\simeq4>\omega_n$, the nucleus is quantized along $\hat{\mathbf{n}}\parallel\mathsf{A}\hat{\mathbf{z}}$ in both electron levels, and only the three $m$-conserving transitions carry intensity, each with weight $\tfrac13$. To second order their Larmor frequencies are
\begin{equation}
\omega_L(m)=\omega_e+mK+\omega^{(2e)}(m)+\omega^{(2n)}(m),
\label{E_full}
\end{equation}
with
\begin{equation}
K=\sqrt{A_{\parallel}^2\cos^2\theta+A_{\perp}^2\sin^2\theta},
\label{E_K}
\end{equation}
where $\theta$ is the angle between $\hat{\mathbf{u}}$ and $\hat{\mathbf{z}}$. $\omega^{(2e)}$ is the second-order shift from the hyperfine terms that flip the electron, and $\omega^{(2n)}$ that from the nuclear Zeeman and quadrupole terms [Supplemental Material, Eqs.~(S15) and (S16)].

\label{app:P1N_results}

In case~1 the JT axis lies along the NV axis and the field, $\theta=0$ ($\tfrac14$ of the population). In case~2 it is one of the three off-axis $\langle111\rangle$ bonds, $\cos^2\theta=\tfrac19$ ($\tfrac34$), and $\hat{\mathbf{n}}$ lies $6.90^{\circ}$ from $\hat{\mathbf{z}}$ and $63.63^{\circ}$ from $\hat{\mathbf{u}}$. Table~\ref{tab:P1_cases} compares the two cases and splits $\delta_m\equiv\omega_L(m)-\omega_e$ into $mK$, $\omega^{(2e)}$, $\omega^{(2n)}$, and the higher-order remainder relative to exact diagonalization of Eq.~\eqref{E_H}; its lower block gives the matching field and transfer parameters of each species from Eq.~\eqref{P1N_matching}.

\paragraph{From case 1 to case 2.} For $m=\pm1$ the change is dominated by the first-order splitting, which contracts from $K=A_{\parallel}=114.00$ to $85.55$~MHz when the JT axis tilts [Figs.~\ref{fig:P1_map}(a) and \ref{fig:P1_map}(b)]; the second-order electron shift adds $+1.09$~MHz to both species, and the nuclear shift $\omega^{(2n)}=\pm0.12$~MHz cancels in their sum. For $m=0$, $\delta_0$ is purely second order and grows from $4.61$ to $6.43$~MHz [Fig.~\ref{fig:P1_map}(c)], because the off-axis JT tensor adds the transverse component $(A_{\parallel}-A_{\perp})\sin\theta\cos\theta$ to $\omega^{(2e)}(0)$. Case~2 therefore narrows the outer pair of P$_1$ lines and pushes the central line up.

\paragraph{From $\omega_L(m)$ to the matching field.} A P$_1$ of species $m$ has Zeeman term $(\omega_e+\delta_m)S_{2z}$ in Eq.~\eqref{Lab_frame_Hamiltonian}, and detuning $D-\omega_{0S_1}-\omega_e-\delta_m$. In the $\Delta$ subspace this acts as a secular coupling, $d_{zz}-J\to d_{zz}-J-\delta_m$ [Eq.~\eqref{H_eff_Split_3}], and Eqs.~\eqref{dZQ_translation} and \eqref{Bpm_explicit} give the doublet of each species,
\begin{equation}
B^{(m)}_{\pm}=\frac{D+d_{zz}-J-\delta_m\mp\sqrt{\big(\omega^{I}_{\mathrm{eff}}\big)^2-2d_{\mathrm{DQ}}^2}}{2\gamma_e},
\label{P1N_matching}
\end{equation}
solved self-consistently, since $\delta_m$ and $\omega^{I}_{\mathrm{eff}}$ depend on $B_0$. In the nomogram of Fig.~\ref{fig:P1_map}(a) the $\delta_m$ and field scales are tied by $B_0=(D-\delta_m)/2\gamma_e$, so each Larmor frequency sits above its doublet.

Twelve lines replace two. Six doublets span $49.12$--$53.21$~mT, and even the central species matches $82~\mu$T (case~1) and $115~\mu$T (case~2) below $D/2\gamma_e$. Over millitesla shifts the translation of Eq.~\eqref{dZQ_translation} is no longer rigid, because $\omega^{I}_{\mathrm{eff}}$ follows the field: from the $m=+1$ to the $m=-1$ line (case~1) it rises from $0.578$ to $0.622$~MHz, so $\kappa$ falls from $0.734$ to $0.683$, the line narrows from $2.63$ to $2.29~\mu$T, and $|\overline{P}|$ rises from $0.333$ to $0.359$. The two cases differ by less than $0.01$ in $\kappa$. Case~2, with three times the weight, dominates the ensemble spectrum. Around $D/2\gamma_e$ the four $m=0$ lines interleave with alternating sign at $-122.6$, $-107.4$, $-89.9$, and $-74.7~\mu$T [Fig.~\ref{fig:P1_map}(d)], only $15$--$18~\mu$T apart, so inhomogeneous broadening beyond a few microtesla, such as that from $d_{zz}$ (Sec.~\ref{sec:res_geometry}), partly cancels the central cluster, while the outer doublets stay isolated.

\section{Pseudo-spin operators and operators of the \texorpdfstring{$\Delta$}{Delta} and \texorpdfstring{$\Sigma$}{Sigma} subspaces}
\label{app:pseudospin}

With the energy-ordered assignment $\ket{+\tfrac{1}{2}}_{\sigma}\equiv\ket{-1}$ and $\ket{-\tfrac{1}{2}}_{\sigma}\equiv\ket{0}$ of Sec.~\ref{sec:pseudospin}, the pseudo-spin operators on the doublet are
\begin{equation}
\begin{aligned}
\sigma_{1x}&=\tfrac{1}{2}\big(\ketbra{-1}{0}+\ketbra{0}{-1}\big),\\
\sigma_{1y}&=\tfrac{1}{2i}\big(\ketbra{-1}{0}-\ketbra{0}{-1}\big),\\
\sigma_{1z}&=\tfrac{1}{2}\big(\ketbra{-1}{-1}-\ketbra{0}{0}\big),
\end{aligned}
\label{sigma_ops}
\end{equation}
with $\sigma_{1+}=\ketbra{-1}{0}$, $[\sigma_{1i},\sigma_{1j}]=i\epsilon_{ijk}\sigma_{1k}$, and $I_{1\sigma}=\ketbra{0}{0}+\ketbra{-1}{-1}$ the identity on the doublet. Because the upper level carries $m_{S_1}=-1$, $\sigma_{1+}=S_{1-}/\sqrt{2}$ on the doublet, and the spin-1 operators are
\begin{equation}
\begin{aligned}
S_{1z}&=-\Big(\sigma_{1z}+\frac{I_{1\sigma}}{2}\Big)+\ketbra{1}{1},\\
S_{1z}^{2}&=\Big(\sigma_{1z}+\frac{I_{1\sigma}}{2}\Big)+\ketbra{1}{1},\\
S_{1x}&=\sqrt{2}\,\sigma_{1x}+\frac{1}{\sqrt{2}}\big(\ketbra{0}{1}+\ketbra{1}{0}\big),\\
S_{1y}&=-\sqrt{2}\,\sigma_{1y}+\frac{i}{\sqrt{2}}\big(\ketbra{0}{1}-\ketbra{1}{0}\big),
\end{aligned}
\label{Conversion_Relations}
\end{equation}
where $\ket{1}$ is the $S_{1z}=1$ eigenstate; the sign changes in $S_{1z}$ and $S_{1y}$ express the reversal $\sigma_{1\pm}\leftrightarrow S_{1\mp}$.

On the $\Delta$ and $\Sigma$ subspaces of Sec.~\ref{sec:pseudospin} the spin-$\tfrac{1}{2}$ operators and identities are
\begin{equation}
\begin{aligned}
S_x^{\Delta}&=\sigma_{1x}S_{2x}+\sigma_{1y}S_{2y},\quad
S_y^{\Delta}=\sigma_{1y}S_{2x}-\sigma_{1x}S_{2y},\\
S_z^{\Delta}&=\tfrac{1}{2}\big(\sigma_{1z}-S_{2z}\big),\quad
I^{\Delta}=\tfrac{1}{2}-2\sigma_{1z}S_{2z},
\end{aligned}
\label{ZQ_ops}
\end{equation}
and
\begin{equation}
\begin{aligned}
S_x^{\Sigma}&=\sigma_{1x}S_{2x}-\sigma_{1y}S_{2y},\quad
S_y^{\Sigma}=\sigma_{1x}S_{2y}+\sigma_{1y}S_{2x},\\
S_z^{\Sigma}&=\tfrac{1}{2}\big(\sigma_{1z}+S_{2z}\big),\quad
I^{\Sigma}=\tfrac{1}{2}+2\sigma_{1z}S_{2z}.
\end{aligned}
\label{DQ_ops}
\end{equation}
Each set obeys the spin algebra, $I^{\Delta}+I^{\Sigma}=1$, and every product of a $\Delta$ and a $\Sigma$ operator vanishes. Inverting,
\begin{equation}
\begin{aligned}
\sigma_{1z}&=S_z^{\Delta}+S_z^{\Sigma},\qquad S_{2z}=S_z^{\Sigma}-S_z^{\Delta},\\
\sigma_{1z}S_{2z}&=\tfrac{1}{4}\big(I^{\Sigma}-I^{\Delta}\big),\qquad
\sigma_{1x}S_{2x}+\sigma_{1y}S_{2y}=S_x^{\Delta}.
\end{aligned}
\label{inverse_ops}
\end{equation}

Substituting Eq.~\eqref{inverse_ops} into Eq.~\eqref{H_doubly_rotating_eff} gives
\begin{align}
\label{H_eff_Qualitative} H_{\mathrm{red}}={}&H_\mathrm{I}+H_{\Delta}+H_{\Sigma},\\
\label{H_eff_Split_1}H_{\mathrm{I}}={}&-\Big(\omega_{0I}+\frac{A_{zz}^{\mathrm{NV}}}{2}\Big)I_z-\frac{A_{zx}^{\mathrm{NV}}}{2}I_x,\\
H_{\Sigma}={}&-\frac{d_{zz}-J}{2}I^{\Sigma}-(\Delta + d_{zz} - J)S_z^\Sigma \notag\\
\label{H_eff_Split_2} &+S_z^{\Sigma}\big(A_{zz}^{\Sigma}I_z+A_{zx}^{\Sigma}I_x\big),\\
H_{\Delta}={}&\frac{d_{zz}-J}{2}I^{\Delta}+(\Delta + d_{zz} - J) S_z^\Delta+\sqrt{2}\,d_{\mathrm{DQ}}S_x^\Delta \notag\\
\label{H_eff_Split_3} &+S_z^{\Delta}\big(A_{zz}^{\Delta}I_z+A_{zx}^{\Delta}I_x\big),
\end{align}
with $A^{\Delta}=-(A^{\mathrm{NV}}+A^{\mathrm{P_1}})$ and $A^{\Sigma}=-A^{\mathrm{NV}}+A^{\mathrm{P_1}}$ for both the $zz$ and $zx$ components. No term connects the two subspaces, because the only transverse electron coupling, $\sqrt{2}\,d_{\mathrm{DQ}}S_x^{\Delta}$, acts within the $\Delta$ subspace.

\section{Switching criterion between the regimes}
\label{app:switching}

The choice between the folded $2\times2$ and the $3\times3$ description is set by the bridge-to-gap ratio $\eta$ of Eq.~\eqref{regimeI_cond}. For a ZQ level coupled to the near DQ state by the matrix element $V$, one quarter of a bridge, across the gap $g_{\mathrm{c}}$, with $\eta=|V|/g_{\mathrm{c}}$, the exact level shift and its second-order approximation are
\begin{equation}
\begin{aligned}
\Delta_{\mathrm{exact}}&=\frac12\left(\sqrt{g_{\mathrm{c}}^2+4V^2}-g_{\mathrm{c}}\right)=g_{\mathrm{c}}\big(\eta^2-\eta^4+\cdots\big),\\
\Delta_{\mathrm{pert}}&=\frac{V^2}{g_{\mathrm{c}}}=g_{\mathrm{c}}\eta^2 .
\end{aligned}
\label{shift_exact_pert}
\end{equation}
The relative error of the second-order shift is $\simeq\eta^2$, and the series converges only for $\eta<\tfrac12$, the condition under which the Schrieffer--Wolff rotation exists~\cite{bravyi2011schrieffer}; beyond it no finite-order $2\times2$ treatment holds. Across the crossover band $0.2\le\eta\le0.3$ the relative error $\eta^2$ rises from $4\%$ to $9\%$. We switch to the $3\times3$ description at its center, $\eta=0.25$, applied to each DQ state separately, and select Regime~III when both ratios exceed it [Fig.~\ref{fig:regimes}(c)].

\section{Dressed elements of the \texorpdfstring{$3\times3$}{3x3} block}
\label{app:cardano}

Folding $\ket{1}$ into the block $\{2,3,4\}$ with Eq.~\eqref{vanVleck} gives the elements of Eq.~\eqref{H_3x3},
\begin{equation}
\begin{aligned}
\alpha'^{\,\mathrm{dr}}_2&=\alpha_2+\frac{\big(B^{\Delta}_{zx}\big)^2}{16(\alpha_2-\alpha_1)},\qquad
\alpha'^{\,\mathrm{dr}}_3=\alpha_3+\frac{\big(B^{\Delta}_{xz}\big)^2}{16(\alpha_3-\alpha_1)},\\
\alpha'^{\,\mathrm{dr}}_4&=\alpha_4+\frac{\big(B^{\Delta}_{xx}\big)^2}{16(\alpha_4-\alpha_1)},\\
B'^{\,\Delta,\mathrm{dr}}_{xx}&=B^{\Delta}_{xx}+\frac{B^{\Delta}_{zx}B^{\Delta}_{xz}}{8}\left(\frac{1}{\alpha_2-\alpha_1}+\frac{1}{\alpha_3-\alpha_1}\right),\\
B'^{\,\Delta,\mathrm{dr}}_{xz}&=B^{\Delta}_{xz}-\frac{B^{\Delta}_{zx}B^{\Delta}_{xx}}{8}\left(\frac{1}{\alpha_2-\alpha_1}+\frac{1}{\alpha_4-\alpha_1}\right),\\
B'^{\,\Delta,\mathrm{dr}}_{zx}&=B^{\Delta}_{zx}-\frac{B^{\Delta}_{xz}B^{\Delta}_{xx}}{8}\left(\frac{1}{\alpha_3-\alpha_1}+\frac{1}{\alpha_4-\alpha_1}\right).
\end{aligned}
\label{red_3x3}
\end{equation}
The eigenvalues of Eq.~\eqref{H_3x3}, and those of the full matrix of Eq.~\eqref{H_matrix} in Regime~III, follow in closed form from Cardano's and Ferrari's solutions of the cubic and the quartic (Supplemental Material, Sec.~S1).

\section{Representative cases of Regimes II and III}
\label{app:regime_cases}

\begin{figure}[t]
    \centering
    \includegraphics[width=\columnwidth]{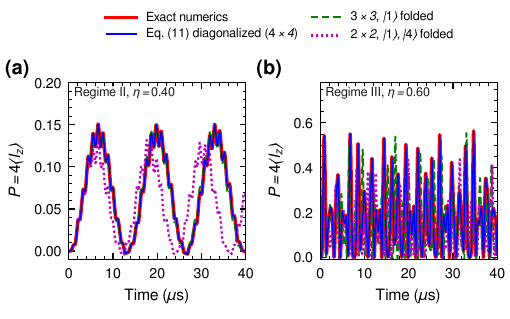}
    \caption{Representative cases of the higher regimes at $B_{+}=51.1144$~mT ($A^{\mathrm{NV}}_{zz(x)}=100$~kHz, $d_{\mathrm{DQ}}=0.30$~MHz, $d_{zz}=0$). (a) Regime~II, $A^{\mathrm{P_1}}_{zz}=0.644$~MHz, $\eta=0.40$. (b) Regime~III, $A^{\mathrm{P_1}}_{zx}=1.605$~MHz, $\eta=0.60$. Thick, exact numerics; thin, Eq.~\eqref{H_matrix} diagonalized; dashed, $3\times3$ block with $\ket{1}$ folded; dotted, $2\times2$ block with $\ket{1}$ and $\ket{4}$ folded.}
    \label{fig:regime_cases}
\end{figure}

Both higher regimes require hyperfine couplings comparable with the ZQ--DQ gaps $g_{\pm}$, of order $1$~MHz. Such couplings belong to a $^{13}$C beyond the first shells around the P$_1$ center, whose resolved couplings fall from $341$~MHz at the nearest carbon~\cite{smith1959electron} to a few megahertz~\cite{cox1994endor,peaker2016assignment}. We take the parameters of Sec.~\ref{sec:res_dip} ($A^{\mathrm{NV}}_{zz}=A^{\mathrm{NV}}_{zx}=100$~kHz, $d_{\mathrm{DQ}}=0.30$~MHz, $d_{zz}=J=0$) at $B_{+}=51.1144$~mT and increase one P$_1$ component. Because $A^{\mathrm{P_1}}$ enters neither $\omega^{I}_{\mathrm{eff}}$ nor $\theta$, the matching field, $\kappa=0.708$, and $|s_{\theta}|=0.083$ stay fixed, and only the couplings of Eq.~\eqref{eff_couplings} change.

\paragraph{Regime~II.} A strong secular coupling, $A^{\mathrm{P_1}}_{zz}=0.644$~MHz ($A^{\mathrm{P_1}}_{zx}=50$~kHz), raises $B^{\Delta}_{zz}/2\omega$ to $0.44$ and closes the gap to the near DQ state to $g_{-}/2\pi=333$~kHz, giving $\eta=0.40$ for $\ket{4}$ and $0.15$ for $\ket{1}$. The folded $2\times2$ block reproduces the exact buildup only over the first oscillation and then drifts in phase [Fig.~\ref{fig:regime_cases}(a)], with a maximum error of $0.11$. The $3\times3$ block of Eq.~\eqref{H_3x3}, solved with Eq.~(S3), agrees with the numerics to within $0.01$. The transfer at $B_{+}$ is reduced to $P_{\max}=0.15$, because $|B^{\Delta}_{xz}|\gg|B^{\Delta}_{zx}|$ and the second-order detuning of Eq.~\eqref{ZQ_splitting} moves the ZQ pair off resonance by more than the drive, displacing the optimum field from $B_{+}$.

\paragraph{Regime~III.} A strong pseudo-secular coupling, $A^{\mathrm{P_1}}_{zx}=1.605$~MHz ($A^{\mathrm{P_1}}_{zz}=50$~kHz), raises the drive to $|B^{\Delta}_{xx}|/2\pi=1.19$~MHz, no longer weak against the DQ splitting ($|B^{\Delta}_{xx}|/8\omega=0.25$), and gives $\eta=0.60$ and $0.42$ for the two DQ states. Neither DQ state can be folded. The $2\times2$ and $3\times3$ descriptions miss the exact buildup by up to $0.48$ and $0.49$ [Fig.~\ref{fig:regime_cases}(b)], whereas the Ferrari solution, Eq.~(S5), reproduces the eigenvalues of Eq.~\eqref{H_matrix} exactly and the numerics to within $10^{-3}$.

\clearpage

\bibliography{refs}

\end{document}

\title{Supplemental Material: Nuclear hyperpolarization through a coupled spin-1 and spin-1/2 electron pair: analytical theory for NV--P\texorpdfstring{$_1$}{1} centers in diamond}

\author{Shubham Kumar Debadatta}
\author{Suraj Halder}
\author{Sheetal Kumar Jain}
\email{skj@iisc.ac.in}
\affiliation{Solid State and Structural Chemistry Unit, Indian Institute of Science, Bengaluru 560012, India}

\date{\today}

\maketitle

Equations, figures, tables, and sections cited without the prefix S refer to the main text.

\section*{S1. Closed-form solutions of the \texorpdfstring{$3\times3$}{3x3} and \texorpdfstring{$4\times4$}{4x4} blocks}

\paragraph{Cardano's solution for Regime II.}
The eigenvalues of Eq.~(25) are the roots $\lambda$ of $\lambda^3-I_1\lambda^2+I_2\lambda-I_3=0$. With $X$, $Y$, $Z$ short for $\tfrac14B'^{\,\Delta,\mathrm{dr}}_{xx}$, $\tfrac14B'^{\,\Delta,\mathrm{dr}}_{zx}$, $\tfrac14B'^{\,\Delta,\mathrm{dr}}_{xz}$, the trace, the sum of principal $2\times2$ minors, and the determinant are
\begin{equation}
\begin{aligned}
I_1={}&\alpha'^{\,\mathrm{dr}}_2+\alpha'^{\,\mathrm{dr}}_3+\alpha'^{\,\mathrm{dr}}_4,\\
I_2={}&\alpha'^{\,\mathrm{dr}}_2\alpha'^{\,\mathrm{dr}}_3+\alpha'^{\,\mathrm{dr}}_2\alpha'^{\,\mathrm{dr}}_4+\alpha'^{\,\mathrm{dr}}_3\alpha'^{\,\mathrm{dr}}_4\\
&-\big(X^2+Y^2+Z^2\big),\\
I_3={}&\alpha'^{\,\mathrm{dr}}_2\alpha'^{\,\mathrm{dr}}_3\alpha'^{\,\mathrm{dr}}_4-\alpha'^{\,\mathrm{dr}}_2Y^2-\alpha'^{\,\mathrm{dr}}_3Z^2-\alpha'^{\,\mathrm{dr}}_4X^2\\
&+2XYZ.
\end{aligned}
\label{invariants}
\end{equation}
The three real roots follow from Cardano's trigonometric form,
\begin{equation}
\begin{aligned}
Q&=\frac{I_1^2-3I_2}{9},\qquad R=\frac{-2I_1^3+9I_1I_2-27I_3}{54},\\
\vartheta_{\mathrm{C}}&=\arccos\frac{R}{Q^{3/2}},
\end{aligned}
\label{cardano_QR}
\end{equation}
\begin{equation}
\lambda_k=\frac{I_1}{3}-2\sqrt{Q}\,\cos\frac{\vartheta_{\mathrm{C}}+2\pi k}{3},\qquad k=0,1,2.
\label{cardano_roots}
\end{equation}
The eigenvectors follow from the adjugate of the shifted matrix, so no numerical diagonalization is needed. The only approximation is the folding.

\paragraph{Ferrari's solution for Regime III.}
With both DQ states active, Eq.~(11) is solved whole. It is traceless, so its eigenvalues $E$ obey the depressed quartic
\begin{equation}
\begin{aligned}
&E^4+pE^2+qE+s=0,\\
&p=-\tfrac12\mathrm{Tr}\,\widetilde{H}_{\mathrm{eff}}^{\,2},\quad q=-\tfrac13\mathrm{Tr}\,\widetilde{H}_{\mathrm{eff}}^{\,3},\quad s=\det\widetilde{H}_{\mathrm{eff}} .
\end{aligned}
\label{quartic}
\end{equation}
With $a^2$ the largest root of the resolvent cubic $y^3+2py^2+(p^2-4s)y-q^2=0$ [solved as in Eq.~\eqref{cardano_roots}], the eigenvalues are
\begin{equation}
\begin{aligned}
E&=\tfrac12\Big[-a\pm\sqrt{-a^2-2p+2q/a}\,\Big],\\
E&=\tfrac12\Big[\phantom{-}a\pm\sqrt{-a^2-2p-2q/a}\,\Big].
\end{aligned}
\label{ferrari_roots}
\end{equation}
For $q=0$ the quartic is biquadratic, $E^2=\tfrac12\big(-p\pm\sqrt{p^2-4s}\big)$. Regime~III is exact and needs no Schrieffer--Wolff transformation.

\section*{S2. First-order average Hamiltonian}
\label{app:AHT}

In the interaction frame of the dressed Zeeman terms of Eq.~(6), $U_{\mathrm{int}}(t)=e^{-i(\omega^{\Delta}_{\mathrm{eff}}S_z^{\Delta}+\omega^{I}_{\mathrm{eff}}I_z)t}$, $B^{\Delta}_{zz}S_z^{\Delta}I_z$ stays static, the bridges oscillate at $\omega^{I}_{\mathrm{eff}}$ and $\omega^{\Delta}_{\mathrm{eff}}$, and $B^{\Delta}_{xx}S_x^{\Delta}I_x$ splits into a double-quantum part at $\omega^{\Delta}_{\mathrm{eff}}+\omega^{I}_{\mathrm{eff}}$ and a zero-quantum part $\tfrac12B^{\Delta}_{xx}\sigma^{\mathrm{ZQ}}_x$ at $\delta=\omega^{\Delta}_{\mathrm{eff}}-\omega^{I}_{\mathrm{eff}}$, with
\begin{equation}
\begin{aligned}
\sigma^{\mathrm{ZQ}}_x&=S_x^{\Delta}I_x+S_y^{\Delta}I_y,\qquad
\sigma^{\mathrm{ZQ}}_y=S_x^{\Delta}I_y-S_y^{\Delta}I_x,\\
\sigma^{\mathrm{ZQ}}_z&=\tfrac12\big(S_z^{\Delta}-I_z\big),
\end{aligned}
\label{ZQ_ops_app}
\end{equation}
which obey the spin-$\tfrac12$ algebra on $\{\ket{2},\ket{3}\}$ and vanish on $\{\ket{1},\ket{4}\}$. Averaging over $\tau=2\pi/\omega^{I}_{\mathrm{eff}}$ removes the bridges and the double-quantum part and leaves
\begin{equation}
\begin{aligned}
H_{\mathrm{AHT}}&=B^{\Delta}_{zz}S_z^{\Delta}I_z
+\frac{B^{\mathrm{eff}}_{xx}}{2}\,e^{i\chi\sigma^{\mathrm{ZQ}}_z}\,\sigma^{\mathrm{ZQ}}_x\,e^{-i\chi\sigma^{\mathrm{ZQ}}_z},\\
B^{\mathrm{eff}}_{xx}&=B^{\Delta}_{xx}\,\frac{\sin\chi}{\chi},\qquad \chi=\frac{\delta\tau}{2}=\pi\frac{\delta}{\omega^{I}_{\mathrm{eff}}}.
\end{aligned}
\label{H_AHT}
\end{equation}
The coherence $s_{\phi}S_x^{\Delta}$ of Eq.~(28) connects the ZQ and DQ pairs and is dropped at this order. Writing $S_z^{\Delta}=\tfrac12(S_z^{\Delta}+I_z)+\sigma^{\mathrm{ZQ}}_z$, where $S_z^{\Delta}+I_z$ commutes with $H_{\mathrm{AHT}}$ and $B^{\Delta}_{zz}S_z^{\Delta}I_z=-B^{\Delta}_{zz}/4$ on the ZQ pair, only $\sigma^{\mathrm{ZQ}}_z$ evolves, rotating about $\sigma^{\mathrm{ZQ}}_x$ at $|B^{\mathrm{eff}}_{xx}|/2$ for $\chi=0$. With $I_z\to c_{\theta}I_z-s_{\theta}I_x$, whose $I_x$ part averages out,
\begin{equation}
P_{\mathrm{AHT}}(t)=-c_{\theta}c_{\phi}\,\frac{1-\cos\big(B^{\mathrm{eff}}_{xx}t/2\big)}{2},
\label{P_AHT}
\end{equation}
so the pumped population passes completely to the nucleus at $t_{\max}$ [Eq.~(20)] and returns at $2t_{\max}$. Compared with Eq.~(29), the amplitude stays at $|c_{\theta}c_{\phi}|$ for every $\chi$, so the Lorentzian is missing. The treatment also presumes a remote DQ block and fails as $g_{\mathrm{c}}$ closes [Eq.~(16)].

\begin{figure*}[tp]
    \centering
    \includegraphics[width=\textwidth]{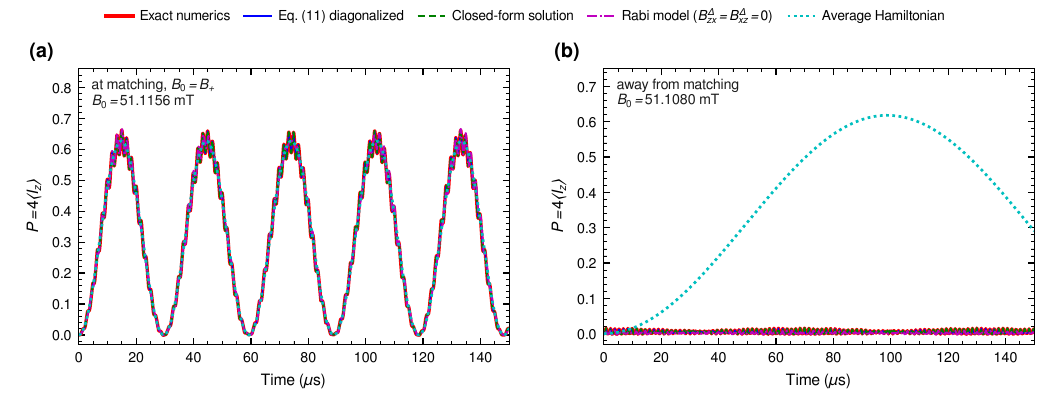}
    \caption{Approximate descriptions against exact numerics over $150~\mu$s: exact diagonalization of Eq.~(11), closed-form solution (Sec.~II~B), Rabi model ($B^{\Delta}_{zx}=B^{\Delta}_{xz}=0$), and average Hamiltonian. (a) At matching, $B_{+}=51.1156$~mT ($A^{\mathrm{NV}}_{zz}=30$~kHz, $A^{\mathrm{NV}}_{zx}=60$~kHz, $A^{\mathrm{P_1}}_{zz(x)}=30$~kHz, $d_{\mathrm{DQ}}=0.31$~MHz). (b) No matching root ($A^{\mathrm{NV}}_{zz(x)}=100$~kHz, $A^{\mathrm{P_1}}_{zz(x)}=50$~kHz, $d_{\mathrm{DQ}}=0.70$~MHz, $B_0=51.108$~mT).}
    \label{fig:methods}
\end{figure*}

Figure~\ref{fig:methods} compares the average Hamiltonian, the Rabi model, the closed-form solution, and the exact diagonalization of Eq.~(11) with the exact numerics. At matching [Fig.~\ref{fig:methods}(a)], $\omega=0.563$~MHz, $c_{\phi}=\pm0.628$, and $|B^{\Delta}_{xx}|/2\pi=67.5$~kHz give $t_{\max}=14.8~\mu$s, and all four descriptions follow the slow exchange. The numerics peak at $P=+0.662$ ($B_{+}$) and $-0.663$ ($B_{-}=51.1283$~mT), against $-c_{\theta}c_{\phi}=\pm0.627$, the excess being the fast modulation at $\omega^{I}_{\mathrm{eff}}$. Away from matching only the average Hamiltonian fails. For a pair with no matching root [Fig.~\ref{fig:methods}(b)] it predicts a full swing to $0.618$, whereas the Lorentzian factor of Eq.~(29), $6.5\times10^{-3}$, holds the exact polarization at or below $\approx0.016$.

\section*{S3. Rigid translation by the secular coupling}

\begin{figure*}[tp]
    \centering
    \includegraphics[width=\textwidth]{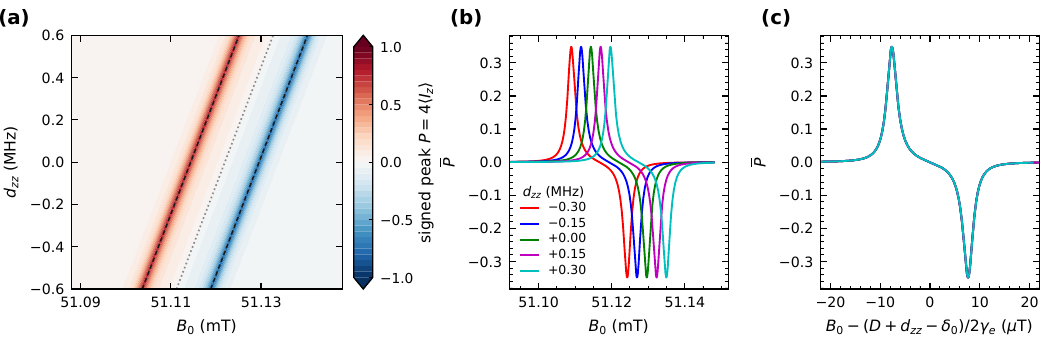}
    \caption{The secular dipolar coupling $d_{zz}$ ($d_{\mathrm{DQ}}=0.30$~MHz, $A^{\mathrm{NV}}_{zz(x)}=100$~kHz, $A^{\mathrm{P_1}}_{zz(x)}=50$~kHz; exact numerics).
    (a) Signed peak polarization over $100~\mu$s versus $B_0$ and $d_{zz}$; dashed, $B_{\pm}$ [Eq.~(31)]; dotted, $B_{\mathrm{c}}$.
    (b) Time-averaged polarization $\overline{P}$ versus $B_0$ for $d_{zz}=-0.30$, $-0.15$, $0$, $0.15$, and $0.30$~MHz.
    (c) The same against $B_0-B_{\mathrm{c}}$, a rigid translation by $d_{zz}/2\gamma_e$ [Eq.~(30)].}
    \label{fig:dZQ}
\end{figure*}

Figure~\ref{fig:dZQ} confirms Eq.~(30) for $d_{zz}$ from $-0.6$ to $+0.6$~MHz. The matching lines in the $(B_0,d_{zz})$ map have slopes of $17.840$ and $17.827~\mu$T/MHz against $1/2\gamma_e=17.841~\mu$T/MHz, their heights stay at $\pm0.349$, and the field profiles collapse onto one curve against $B_0-B_{\mathrm{c}}$. For a real pair with $J=0$, $d_{\mathrm{DQ}}-d_{zz}=b$ [Eq.~(3)] restricts $d_{zz}$ to $\le0.10$~MHz at $d_{\mathrm{DQ}}=0.30$~MHz. The larger values in Fig.~\ref{fig:dZQ} treat $d_{zz}$ as a free parameter, which is legitimate because the dynamics depend on it only through $\Delta+d_{zz}-J$.

\section*{S4. Transfer at matching versus the double-quantum coupling}

Table~\ref{tab:dDQ} compares the exact numerics with Eqs.~(35) and (37). On the narrowest lines maximum transfer occurs $0.07~\mu$T below $B_{+}$, the van Vleck detuning of Eq.~(24) ($-0.069~\mu$T predicted, $-0.072~\mu$T numerically at $d_{\mathrm{DQ}}=0.05$~MHz); it matters only for $d_{\mathrm{DQ}}\lesssim0.15$~MHz.

\begin{table*}[tp]
\caption{Transfer at $B_{+}$ versus $d_{\mathrm{DQ}}$ ($d_{zz}=0$, $A^{\mathrm{NV}}_{zz(x)}=100$~kHz, $A^{\mathrm{P_1}}_{zz(x)}=50$~kHz, $\omega^{I}_{\mathrm{eff}}=0.600$~MHz). $P_{\max}$, $t_{\max}$, and $\Delta B_{\mathrm{FWHM}}$ from exact numerics; ``th.'', Eqs.~(35) and (37).}
\label{tab:dDQ}
\begin{ruledtabular}
\begin{tabular}{ccccccccccc}
$d_{\mathrm{DQ}}$ (MHz) & $\kappa$ & $B_{+}$ (mT) & $c_{\phi}$ & $|B^{\Delta}_{xx}|/2\pi$ (kHz) &
$P_{\max}$ & th. & $t_{\max}$ ($\mu$s) & th. & $\Delta B_{\mathrm{FWHM}}$ ($\mu$T) & th. \\
\hline
0.05 & 0.118 & 51.11135 & 0.993 & 16.1 & 0.995 & 0.990 & 62.4 & 62.0 & 0.29 & 0.29 \\
0.10 & 0.236 & 51.11157 & 0.972 & 32.3 & 0.983 & 0.968 & 31.8 & 31.0 & 0.60 & 0.59 \\
0.15 & 0.353 & 51.11196 & 0.935 & 48.4 & 0.960 & 0.932 & 20.3 & 20.7 & 0.94 & 0.92 \\
0.20 & 0.471 & 51.11254 & 0.882 & 64.5 & 0.908 & 0.879 & 14.5 & 15.5 & 1.33 & 1.31 \\
0.25 & 0.589 & 51.11333 & 0.808 & 80.7 & 0.832 & 0.805 & 13.0 & 12.4 & 1.80 & 1.78 \\
0.30 & 0.707 & 51.11440 & 0.707 & 96.8 & 0.749 & 0.705 & 10.2 & 10.3 & 2.44 & 2.44 \\
0.35 & 0.824 & 51.11592 & 0.566 & 112.9 & 0.612 & 0.564 & 8.8 & 8.9 & 3.42 & 3.56 \\
0.40 & 0.942 & 51.11839 & 0.335 & 129.1 & 0.431 & 0.334 & 7.4 & 7.7 & 4.89 & 6.88 \\
\end{tabular}
\end{ruledtabular}
\end{table*}

\section*{S5. Dipolar couplings versus NV--P\texorpdfstring{$_1$}{1} separation}

For two electron spins $b=52.0$~MHz~nm$^3/r^3$. Table~\ref{tab:strengths} converts $b$ into the quantities of Sec.~III~A, namely the largest drive $3b/2$, the range of $d_{zz}$ and of the field shift $d_{zz}/2\gamma_e$, and the fraction of orientations satisfying Eq.~(34) for $\omega^{I}_{\mathrm{eff}}=0.600$~MHz. With $u=\cos\vartheta$ uniform on $[0,1]$, $\kappa=\kappa_{\max}(1-u^2)$, where $\kappa_{\max}=3b/\sqrt2\,\omega^{I}_{\mathrm{eff}}$ is the value at $\vartheta=90^{\circ}$, so the fraction of orientations with $\kappa\leq1$ is
\begin{equation}
f(r)=1-\sqrt{\Big[1-\frac{1}{\kappa_{\max}}\Big]_{+}},
\label{f_orient}
\end{equation}
with $[x]_{+}=\max(x,0)$. For $r\geq5.7$~nm ($\kappa_{\max}\leq1$) every orientation can match, and at $r\approx6.4$~nm the optimum $d_{\mathrm{DQ}}=\omega^{I}_{\mathrm{eff}}/2$ is reached at $\vartheta=90^{\circ}$. Close pairs match only in a narrow cone about $\mathbf{B}_0$ ($0.3\%$ of orientations at $r=1$~nm), and their $d_{zz}\simeq-b$ moves their lines far from the anti-crossing ($-0.93$~mT at $r=1$~nm).

\begin{table*}[tp]
\caption{NV--P$_1$ dipolar constant $b$ versus separation $r$, the resulting ranges of the dipolar couplings and of the field shift $d_{zz}/2\gamma_e$, and the fraction $f$ of orientations with a matching root ($\omega^{I}_{\mathrm{eff}}=0.600$~MHz). Last column: NV--$^{13}$C dipolar constant.}
\label{tab:strengths}
\begin{ruledtabular}
\begin{tabular}{ccccccc}
$r$ (nm) & $b$ (e--e) & $d_{\mathrm{DQ}}^{\max}=\tfrac32b$ & $d_{zz}\in[-b,\,b/2]$ & $d_{zz}/2\gamma_e$ ($\mu$T) & $f$ & $b$ (e--n) \\
\hline
0.5  & 416 MHz  & 624 MHz  & $[-416,\,208]$ MHz & $[-7428,\,3714]$ & 0.0003 & 159 kHz \\
1.0  & 52.0 MHz & 78.1 MHz & $[-52.0,\,26.0]$ MHz & $[-928,\,464]$ & 0.0027 & 19.9 kHz \\
2.0  & 6.51 MHz & 9.76 MHz & $[-6.51,\,3.25]$ MHz & $[-116,\,58]$ & 0.022 & 2.49 kHz \\
3.0  & 1.93 MHz & 2.89 MHz & $[-1.93,\,0.96]$ MHz & $[-34.4,\,17.2]$ & 0.076 & 736 Hz \\
5.0  & 416 kHz  & 624 kHz  & $[-416,\,208]$ kHz & $[-7.43,\,3.71]$ & 0.43 & 159 Hz \\
6.0  & 241 kHz  & 361 kHz  & $[-241,\,120]$ kHz & $[-4.30,\,2.15]$ & 1 & 92 Hz \\
7.0  & 152 kHz  & 228 kHz  & $[-152,\,76]$ kHz & $[-2.71,\,1.35]$ & 1 & 58 Hz \\
10.0 & 52.0 kHz & 78.1 kHz & $[-52.0,\,26.0]$ kHz & $[-0.93,\,0.46]$ & 1 & 19.9 Hz \\
\end{tabular}
\end{ruledtabular}
\end{table*}

\section*{S6. Time-domain buildups of the hyperfine sweeps}
\label{app:P1_time}
\label{app:NV_time}

\begin{figure*}[tp]
    \centering
    \includegraphics[width=\textwidth]{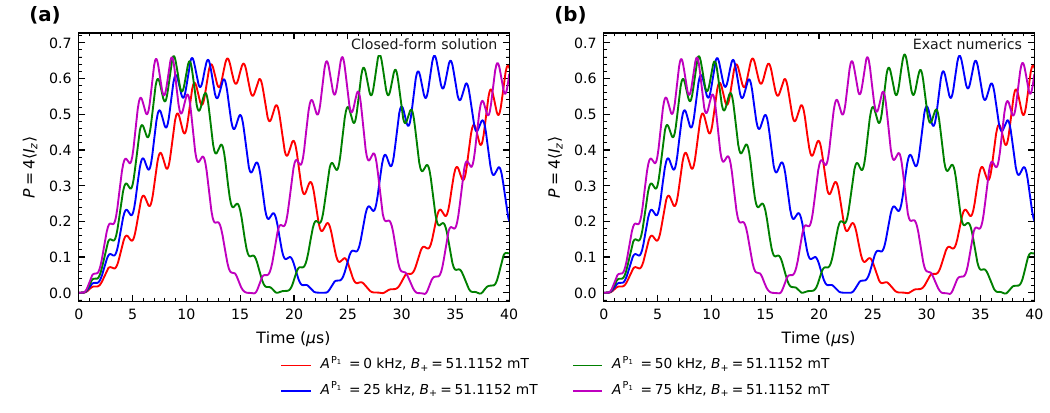}
    \caption{Buildups of the P$_1$ hyperfine sweep, $A^{\mathrm{P_1}}\equiv A^{\mathrm{P_1}}_{zz}=A^{\mathrm{P_1}}_{zx}=0$, $25$, $50$, and $75$~kHz ($A^{\mathrm{NV}}_{zz(x)}=100$~kHz, $d_{\mathrm{DQ}}=0.33$~MHz), each at its $B_{+}$ (legend). (a) Closed-form solution; (b) exact numerics. Spectra in Fig.~6.}
    \label{fig:P1_time}
\end{figure*}

Figure~\ref{fig:P1_time} shows the buildups of the P$_1$ sweep (Sec.~III~B) over the first $40~\mu$s, each at its $B_{+}$. The drive $|B^{\Delta}_{xx}|/2\pi=71.1$, $88.9$, $106.6$, and $124.4$~kHz follows the ratio $100:125:150:175$ of $A^{\mathrm{NV}}+A^{\mathrm{P_1}}$, while the matching fields and the peak polarization stay fixed. The closed-form solution and the exact numerics are indistinguishable on this scale. The irregular ripple of depth $\simeq0.05$ on the slow exchange is resolved in Fig.~6(b) into the two nuclear doublets of Eq.~(42); the $40~\mu$s window resolves only $25$~kHz, hence the $400~\mu$s records of Sec.~III~C.

\begin{figure*}[tp]
    \centering
    \includegraphics[width=\textwidth]{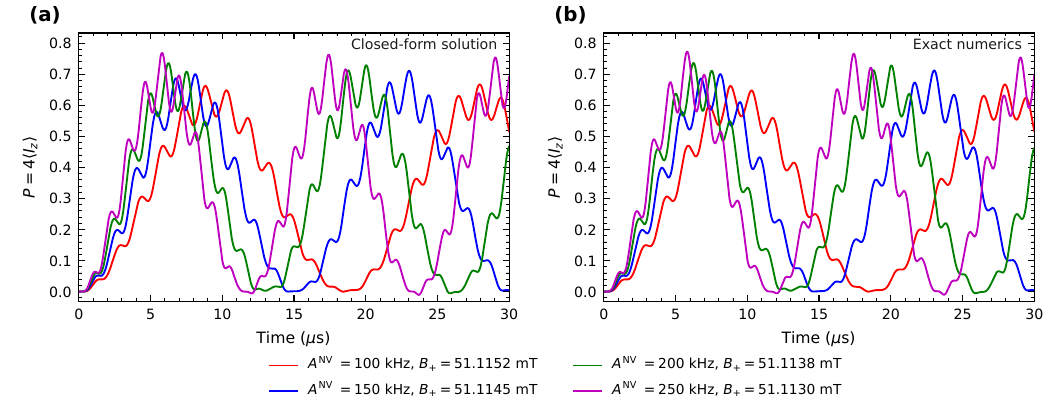}
    \caption{Buildups of the NV hyperfine sweep, $A^{\mathrm{NV}}\equiv A^{\mathrm{NV}}_{zz}=A^{\mathrm{NV}}_{zx}=100$, $150$, $200$, and $250$~kHz ($A^{\mathrm{P_1}}_{zz(x)}=50$~kHz, $d_{\mathrm{DQ}}=0.33$~MHz, $d_{zz}=0$), each at its $B_{+}$ (legend). (a) Closed-form solution; (b) exact numerics. Larger $A^{\mathrm{NV}}$ raises $\omega^{I}_{\mathrm{eff}}$ (larger $c_{\phi}$ and amplitude) and $|B^{\Delta}_{xx}|$ (faster transfer). Spectra in Fig.~\ref{fig:NV}.}
    \label{fig:NV_time}
\end{figure*}

Figure~\ref{fig:NV_time} shows the buildups of the NV sweep (Sec.~III~B) over the first $30~\mu$s, each at its $B_{+}$. The drive $|B^{\Delta}_{xx}|/2\pi$ grows from $106.6$ to $163.9$~kHz, so $2\pi/|B^{\Delta}_{xx}|$ falls from $9.4$ to $6.1~\mu$s, against $8.8$ to $5.8~\mu$s for the first exact maximum. The modulation depth follows $|s_{\theta}|$, and the bridges grow but stay in Regime~I ($\eta\leq0.107$). The closed-form solution and the numerics agree to within $9\times10^{-3}$ over this window; Sec.~S10 traces the residual to a sub-kilohertz shift of the Bohr frequencies, which the $30~\mu$s window (resolution $33$~kHz) cannot resolve.

\section*{S7. Field maps versus the hyperfine couplings}

\begin{figure*}[tp]
    \centering
    \includegraphics[width=\textwidth]{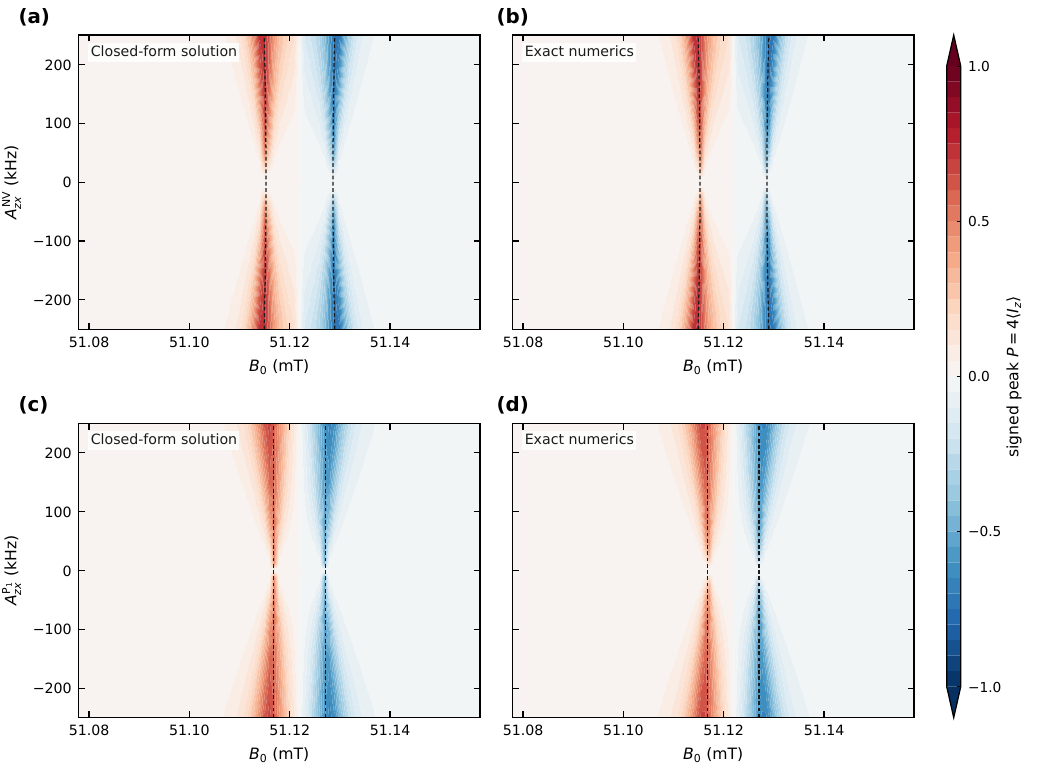}
    \caption{Signed peak polarization over $100~\mu$s, $51.08$--$51.16$~mT ($d_{\mathrm{DQ}}=0.33$~MHz, $d_{zz}=0$); dashed, $B_{\pm}$ [Eq.~(14)]. (a),(b) Versus $A^{\mathrm{NV}}_{zx}$ ($A^{\mathrm{NV}}_{zz}=100$~kHz, $A^{\mathrm{P_1}}=0$). (c),(d) Versus $A^{\mathrm{P_1}}_{zx}$ ($A^{\mathrm{P_1}}_{zz}=100$~kHz, $A^{\mathrm{NV}}=0$). (a),(c) Closed-form solution; (b),(d) exact numerics. Transfer is quenched where the pseudo-secular component vanishes ($\mathsf{C}=0$).}
    \label{fig:maps}
\end{figure*}

Figure~\ref{fig:maps} scans the pseudo-secular hyperfine components over $51.08$--$51.16$~mT ($d_{\mathrm{DQ}}=0.33$~MHz, $d_{zz}=0$). Two matching lines of opposite sign appear [Eq.~(14)], nearly independent of the scanned coupling. In the NV map [Figs.~\ref{fig:maps}(a) and \ref{fig:maps}(b), $A^{\mathrm{P_1}}=0$], $A^{\mathrm{NV}}_{zx}$ enters $\omega^{I}_{\mathrm{eff}}$ only quadratically, and $B_{+}$ moves from $51.1153$~mT at $A^{\mathrm{NV}}_{zx}=0$ to $51.1149$~mT at $250$~kHz. In the P$_1$ map [Figs.~\ref{fig:maps}(c) and \ref{fig:maps}(d), $A^{\mathrm{NV}}=0$], $A^{\mathrm{P_1}}$ is absent from $\omega^{I}_{\mathrm{eff}}$ and the lines stay at $51.1168$ and $51.1271$~mT. Both maps are quenched along the zero of the scanned component. With $A^{\mathrm{NV}}_{zx}=0$ (or $A^{\mathrm{P_1}}_{zx}=0$) and the other electron uncoupled, $s_{\theta}=0$ and $A^{\Delta}_{zx}=0$, so $\mathsf{C}=B^{\Delta}_{xx}=0$ [Eq.~(33)]. Within the $100~\mu$s window the polarization grows with $|A_{zx}|$, because $t_{\max}\propto1/|\mathsf{C}|$.

The secular components behave differently. With $A^{\mathrm{NV}}=0$, $\theta=\pi$ exactly and $A^{\mathrm{P_1}}_{zz}$ appears only in $B^{\Delta}_{zz}$ and $B^{\Delta}_{xz}$; it acts only through the second-order detuning of Eq.~(24), changing the peak polarization by less than $0.1$ over $\pm250$~kHz and leaving the matching fields in place. $A^{\mathrm{NV}}_{zz}$ acts through $\omega^{I}_{\mathrm{eff}}$, $\theta$, and $\mathsf{C}$. The matching fields follow $\omega^{I}_{\mathrm{eff}}$, and at $B_{+}$, $|\mathsf{C}|/2\pi$ decreases smoothly from $99.6$ to $81.2$~kHz as $A^{\mathrm{NV}}_{zz}$ goes from $0$ to $250$~kHz, with no new structure. The closed-form solution reproduces all five computed field maps. These are the dipolar map of Fig.~4, the two pseudo-secular maps of Fig.~\ref{fig:maps}, and the two secular maps versus $A^{\mathrm{NV}}_{zz}$ and $A^{\mathrm{P_1}}_{zz}$, which are not shown because they contain no further structure.

\section*{S8. One-sided Fourier transform of the sampled buildups}
\label{app:FT}

A buildup is causal, finite ($0\le t<T$), sampled ($t_n=n\,\Delta t$), and biased by a large constant $P_0\simeq0.31$ next to oscillations as small as $10^{-3}$. In a magnitude spectrum the dispersion tail of the constant and the truncation sidelobes, up to $22\%$ of each line, bury the weakest lines. We therefore use a one-sided, apodized, absorption-mode transform, as for free-induction decays. With $P_n=P(t_n)$, $n=0,\dots,N-1$,
\begin{equation}
\begin{aligned}
A(\nu_k)&=\frac{2\,\mathrm{Re}\sum_{n}w_n\big(P_n-\widehat{P}_0\big)e^{-i2\pi\nu_kt_n}}{\sum_n w_n},\\
\widehat{P}_0&=\frac{\sum_n w_nP_n}{\sum_n w_n},
\end{aligned}
\label{FT_def}
\end{equation}
on $\nu_k=k/(N_{\mathrm{fft}}\Delta t)$ with $N_{\mathrm{fft}}\geq8N$. The weights $w_n$ are the second half of a four-term Blackman--Harris window (peak sidelobes $-92$~dB), which falls from $1$ at $t=0$ to zero at $t=T$ and removes the truncation sidelobes, with $w_0$ halved (trapezoid rule) to avoid a constant baseline. Subtracting the window-weighted mean $\widehat{P}_0$, an estimate of $P_0$, removes the constant and its tail. The real part keeps only the absorption; since every cosine in Eq.~(41) starts in phase at $t=0$, no phase correction is needed and each line keeps its sign.

A single line $a\cos(2\pi\nu_0t)$ maps onto a real, even peak of height $a$ at $\nu_0$, so the transform is calibrated in units of polarization, with a line width set by $T$ and the window alone. We use $T=400~\mu$s and $\Delta t=20$~ns ($N=20\,000$, $N_{\mathrm{fft}}=2^{18}$), giving a line width of $3.34$~kHz, a grid of $0.19$~kHz, and a Nyquist frequency of $25$~MHz, far above the highest line near $1.4$~MHz. Line positions are refined by parabolic interpolation through the three samples around each extremum. On a synthetic sum of six lines with amplitudes from $3\times10^{-4}$ to $0.31$ on a constant of $0.31$, the procedure returns all frequencies, signed amplitudes, and the constant to within $10^{-6}$.

\section*{S9. Fourier analysis of the P\texorpdfstring{$_1$}{1} hyperfine sweep}

Figure~6 shows the transform of the buildups of Fig.~\ref{fig:P1_time}, extended to $T=400~\mu$s. For $A^{\mathrm{P_1}}=0$, $\omega/2\pi=599.45$~kHz, $c_{\theta}=-0.9965$, $s_{\theta}=-0.0834$, $c_{\phi}=0.6276$, $s_{\phi}=0.7785$, $B^{\Delta}_{zz}/2\pi=67.78$~kHz, $|B^{\Delta}_{xx}|/2\pi=71.09$~kHz, and $g_{\pm}/2\pi=633.3$ and $565.6$~kHz. At second order the bridges shift $\alpha_1$ by $[(B^{\Delta}_{zx})^2+(B^{\Delta}_{xz})^2]/16g_{+}$ and $\alpha_4$ by $-[(B^{\Delta}_{zx})^2+(B^{\Delta}_{xz})^2]/16g_{-}$, plus $\pm(B^{\Delta}_{xx})^2/32\omega$ from the direct DQ coupling $B^{\Delta}_{xx}$.

\paragraph{One spectrum, six lines.} Every closed-form line with $|a|\geq5\times10^{-4}$ appears in the transform of the exact numerics, with frequencies within $0.085$~kHz and signed amplitudes within $3.7\times10^{-4}$, and the constants agree ($\widehat{P}_0=P_0=0.3103$ at $A^{\mathrm{P_1}}=0$). The DQ line near $1.20$~MHz stays at $\leq10^{-3}$, because neither the initial state nor the observable connects $\ket{1}$ and $\ket{4}$ directly.

\paragraph{The flip-flop line.} The dominant line [Fig.~6(a)] lies at $\nu_{\mathrm{s}}=35.667$, $44.670$, $53.732$, and $62.864$~kHz, with $a_{\mathrm{s}}=-0.310$ to $-0.306$. Its position grows as $1:1.252:1.506:1.763$, close to $100:125:150:175$, the ratio of $A^{\mathrm{NV}}+A^{\mathrm{P_1}}$, which is the frequency-domain statement that $B^{\Delta}_{xx}$ scales with the summed field. The first-order value $|B^{\Delta}_{xx}|/4\pi=35.544$--$62.202$~kHz lies $0.12$--$0.66$~kHz below the lines, whereas the van Vleck expression [Eqs.~(22) and (23)] reproduces all four to $0.001$~kHz. The excess comes mainly from the renormalized drive, $B^{\Delta,\mathrm{dr}}_{xx}/B^{\Delta}_{xx}=4\omega^2/[4\omega^2-(B^{\Delta}_{zz})^2]$, which grows with $(B^{\Delta}_{zz})^2\propto(A^{\mathrm{NV}}+A^{\mathrm{P_1}})^2$, with a smaller contribution from $\alpha^{\mathrm{dr}}_2-\alpha^{\mathrm{dr}}_3$. The amplitude falls below the no-bridge value $c_{\theta}c_{\phi}/2=-0.313$ by $0.002$--$0.007$, the weight transferred to the fast lines by the sum rule.

\paragraph{The nuclear doublets.} The transform resolves the two doublets of Eq.~(42) around $\omega/2\pi$ [Fig.~6(b)]. For $A^{\mathrm{P_1}}=0$ they lie at $549.20$, $584.87$~kHz (lower) and $616.73$, $652.40$~kHz (upper); both splittings equal $\nu_{\mathrm{s}}=35.67$~kHz, identifying them as flip-flop-dressed nuclear transitions. The centers, $567.03$ and $634.57$~kHz, are $67.53$~kHz apart, against $B^{\Delta}_{zz}/2\pi=67.78$~kHz. At $A^{\mathrm{P_1}}=75$~kHz the lines move to $513.53$, $576.40$, $630.82$, and $693.68$~kHz, and the center separation to $117.28$~kHz, against $B^{\Delta}_{zz}/2\pi=118.61$~kHz. The fast modulation of the buildups is therefore not one oscillation at $\omega^{I}_{\mathrm{eff}}$ but the beat of four lines, with an envelope repeating at $\nu_{\mathrm{s}}$ and $B^{\Delta}_{zz}/2\pi$, hence its irregular look in Fig.~\ref{fig:P1_time}. Over $0\leq A^{\mathrm{P_1}}\leq100$~kHz [Fig.~6(c)], the flip-flop frequency and the center separation are linear in $A^{\mathrm{P_1}}$ to first order, with slopes $\kappa\,\partial|\mathsf{C}|/\partial A^{\mathrm{P_1}}$ and $c_{\phi}\,\partial\mathsf{C}'/\partial A^{\mathrm{P_1}}$; the departures of $1$--$5$~kHz, larger than the line width, are the van Vleck shifts of the bridges, resolved directly.

\paragraph{Intensity transfer between the doublets.} The amplitudes [Fig.~6(d)] carry the clearest signature of the bridges. Without bridges all four fast lines would have $|a|=s_{\phi}|s_{\theta}|/4=0.0162$. Instead, at $A^{\mathrm{P_1}}=0$ the upper doublet carries $-0.0239$ and $+0.0232$ and the lower only $+0.0073$ and $-0.0061$. With growing $A^{\mathrm{P_1}}$ the upper doublet strengthens ($-0.0281$, $+0.0273$ at $75$~kHz), while the lower weakens, passes through zero, and reverses sign ($-0.0011$, $+0.0031$). Equation~(43) gives the mean doublet amplitudes to within $5\times10^{-4}$, because the bridge tilt of the nuclear axis interferes constructively with the hyperfine tilt in the upper doublet and destructively in the lower. Equation~(44) places the extinction at $A^{\mathrm{P_1}}=59.3$~kHz; the two members cross zero on either side, at $51.0$ and $65.7$~kHz, because the second-order ZQ detuning, Eq.~(24), slightly unbalances the two ZQ eigenstates.

\section*{S10. Fourier analysis of the NV hyperfine sweep}

\begin{figure*}[tp]
    \centering
    \includegraphics[width=\textwidth]{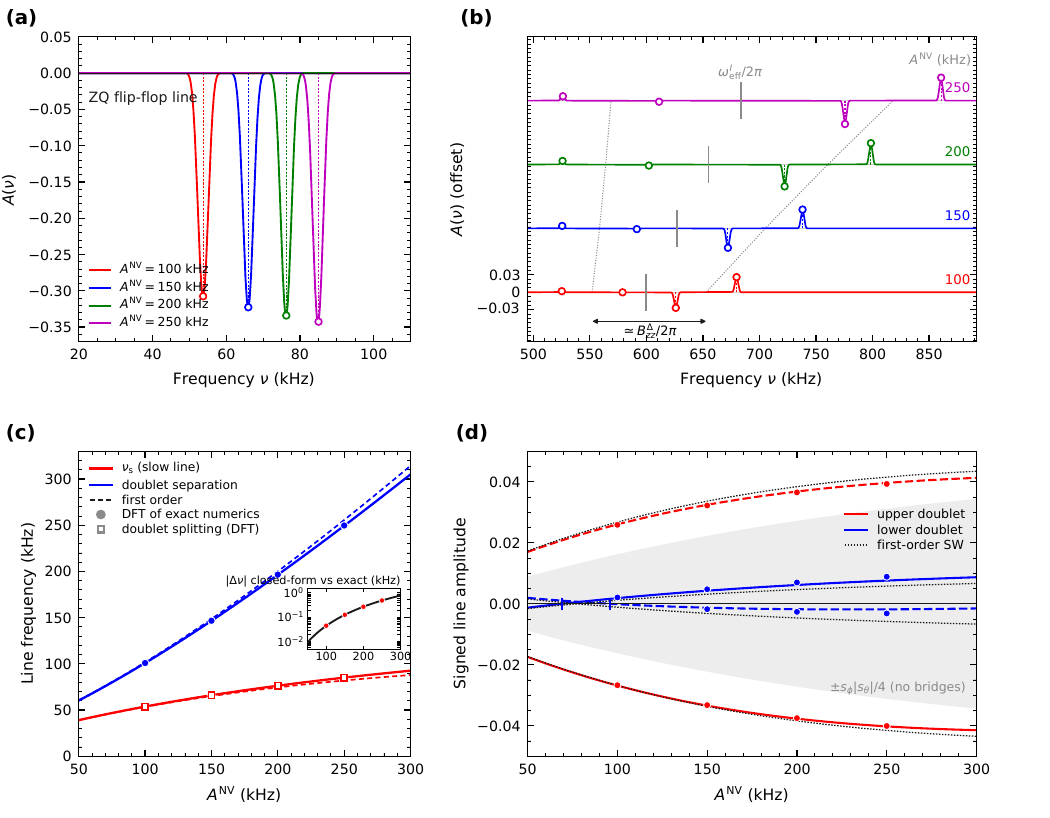}
    \caption{Fourier analysis of the NV hyperfine sweep ($A^{\mathrm{NV}}\equiv A^{\mathrm{NV}}_{zz}=A^{\mathrm{NV}}_{zx}$; $A^{\mathrm{P_1}}_{zz(x)}=50$~kHz, $d_{\mathrm{DQ}}=0.33$~MHz, $d_{zz}=0$; each buildup at its own $B_{+}$). Lines, transform $A(\nu)$ [Eq.~\eqref{FT_def}] of the exact numerics; open circles and dotted stems, closed-form line spectrum [Eq.~(41)].
    (a) ZQ flip-flop line for $A^{\mathrm{NV}}=100$, $150$, $200$, and $250$~kHz.
    (b) Nuclear doublets, offset vertically; gray ticks, $\omega^{I}_{\mathrm{eff}}/2\pi$; dotted lines join the doublet centers; arrow, center separation $\simeq B^{\Delta}_{zz}/2\pi$ at $100$~kHz.
    (c) Flip-flop line (red) and center separation (blue) versus $A^{\mathrm{NV}}$: closed-form solution (solid), first order (dashed), transform of numerics (filled circles); open squares, doublet splitting. Inset: largest frequency error of the closed-form solution relative to exact Eq.~(11) (line) and to the transform (circles).
    (d) Signed amplitudes of the four fast lines (red, upper doublet; blue, lower; solid/dashed, lower/higher-frequency member): transform (circles) and Eq.~(43) (dotted). Shaded band, $\pm s_{\phi}|s_{\theta}|/4$; ticks, sign changes of the lower doublet at $69.0$ and $95.9$~kHz.}
    \label{fig:NV}
\end{figure*}

Figure~\ref{fig:NV} shows the transform of the exact numerics for the buildups of Fig.~\ref{fig:NV_time}, extended to $T=400~\mu$s, with the closed-form line spectrum overlaid. Unlike $A^{\mathrm{P_1}}$, $A^{\mathrm{NV}}$ changes every first-order quantity. From $100$ to $250$~kHz, $\omega/2\pi$ rises from $599.45$ to $683.86$~kHz, $\kappa$ falls from $0.7785$ to $0.6824$, $c_{\phi}$ rises from $0.6276$ to $0.7309$, $|s_{\theta}|$ rises from $0.0834$ to $0.1828$, and $B_{+}$ moves from $51.1152$ to $51.1130$~mT.

\paragraph{One spectrum, and a measured truncation error.} The transform of the exact numerics contains the six lines of Eq.~(41) and nothing else above $5\times10^{-4}$ below $25$~MHz, in both sweeps. The numerical eigen-decomposition of Eq.~(11) reproduces every line to better than $10^{-3}$~kHz in frequency and $4\times10^{-6}$ in amplitude, so Eq.~(11) is exact for these buildups. The closed-form solution places its lines up to $0.49$~kHz above the exact ones at $A^{\mathrm{NV}}=250$~kHz, with amplitude errors up to $1.3\times10^{-3}$. This truncation error of the second-order folding grows from $0.01$~kHz at $A^{\mathrm{NV}}=50$~kHz to $0.79$~kHz at $300$~kHz [inset of Fig.~\ref{fig:NV}(c)], while $\eta$ grows from $0.039$ to $0.122$, i.e., as $\eta^{3.8}$ ($\eta^{3.7}$ for the P$_1$ sweep), between the third- and fourth-order terms omitted by the folding. In the time domain it appears only as a $9\times10^{-3}$ difference between the closed-form trace and the numerics.

\paragraph{The flip-flop line.} In the closed-form spectrum, the dominant line [Fig.~\ref{fig:NV}(a)] lies at $\nu_{\mathrm{s}}=53.732$, $65.992$, $76.296$, and $85.041$~kHz, with $a_{\mathrm{s}}=-0.308$ to $-0.343$. Its position grows as $1:1.228:1.420:1.583$, well below the ratio $1:1.333:1.667:2$ of $A^{\mathrm{NV}}+A^{\mathrm{P_1}}$, because $\nu_{\mathrm{s}}=\kappa|\mathsf{C}|/4\pi$ to first order; $|\mathsf{C}|$ grows with the summed hyperfine field, but $\kappa$ falls as $A^{\mathrm{NV}}$ raises $\omega^{I}_{\mathrm{eff}}$. The NV coupling thus accelerates the transfer less than proportionally, whereas the P$_1$ coupling, which leaves $\kappa$ unchanged, accelerates it proportionally. The first-order value $|B^{\Delta}_{xx}|/4\pi=53.316$--$81.930$~kHz lies $0.42$--$3.11$~kHz below the lines, and the van Vleck dressing accounts for this shift. The amplitude follows $a_{\mathrm{s}}\simeq c_{\theta}c_{\phi}/2$, reflecting the larger transferable population seen in the time domain.

\paragraph{The nuclear doublets.} The doublets move apart [Fig.~\ref{fig:NV}(b)], from $525.21$, $578.94$~kHz (lower) and $626.05$, $679.78$~kHz (upper) at $A^{\mathrm{NV}}=100$~kHz to $526.23$, $611.27$~kHz and $775.68$, $860.72$~kHz at $250$~kHz, each split by $\nu_{\mathrm{s}}$. The upper center climbs from $652.91$ to $818.20$~kHz, the lower only from $552.08$ to $568.75$~kHz. In the configuration picture of Eq.~(42) the centers are $\omega\pm c_{\phi}\mathsf{C}'/2$; $\omega$ grows with $A^{\mathrm{NV}}_{zz}/2$ and $c_{\phi}\mathsf{C}'/2$ with $c_{\phi}(A^{\mathrm{NV}}+A^{\mathrm{P_1}})/2$, so the two add in the upper center and nearly cancel in the lower. The center separation, $100.84$ rising to $249.46$~kHz, follows $B^{\Delta}_{zz}/2\pi=101.67$ to $255.67$~kHz [Fig.~\ref{fig:NV}(c)], growing faster than the hyperfine sum because $c_{\phi}$ grows too. The mean of the centers tracks $\omega^{I}_{\mathrm{eff}}/2\pi$ [ticks in Fig.~\ref{fig:NV}(b)], offset upward by $3.1$--$9.6$~kHz by the second-order shifts of $\ket{1}$ and $\ket{4}$; the transform therefore measures $\omega^{I}_{\mathrm{eff}}$, through which $A^{\mathrm{NV}}$ sets $\kappa$ and the matching fields. The DQ line at $\omega/\pi$ moves from $1205.0$ to $1386.9$~kHz, its amplitude growing from $-0.0008$ to $-0.0021$.

\paragraph{Amplitudes: interference at a fixed ratio.} The no-bridge fast-line amplitude $s_{\phi}|s_{\theta}|/4$ rises from $0.0162$ to $0.0312$ [shaded band in Fig.~\ref{fig:NV}(d)]. The upper doublet lies above it, at $|a_{\mathrm{u}}|=0.0264$, $0.0329$, $0.0373$, and $0.0399$ (mean of both members), within $4\%$ of $0.0268$, $0.0336$, $0.0384$, and $0.0416$ from Eq.~(43). The lower doublet stays far below, at $+0.0019$, $-0.0001$ ($100$~kHz) and $+0.0076$, $-0.0018$ ($250$~kHz). Equation~(44) explains why the two sweeps differ. In the P$_1$ sweep the hyperfine tilt is fixed while the bridge tilt grows, so the two cross and the lower doublet changes sign. In the NV sweep both tilts grow, and their ratio in the lower doublet falls from $1.17$ at $50$~kHz to $0.94$ at $100$~kHz and saturates near $0.85$. The two members cross zero at $A^{\mathrm{NV}}=69.0$ and $95.9$~kHz, below the sweep; beyond, the lower doublet stays at $12$--$15\%$ of its no-bridge value and the upper doublet at about $1.3$ times it. In the NV sweep the bridges thus fix the intensity ratio of the doublets rather than extinguishing one.

\section*{S11. Derivation of the effective Larmor frequencies of the P\texorpdfstring{$_1$}{1} electron coupled to its \texorpdfstring{$^{14}$}{14}N nucleus}

\paragraph{Hamiltonian and energy hierarchy.}
Writing $h_x$, $h_y$ for the nuclear operators multiplying $S_x$, $S_y$ in Eq.~(A1) and $h_{\pm}=h_x\pm ih_y$,
\begin{equation}
\begin{aligned}
H={}&\underbrace{\omega_eS_z+S_z(\mathsf{A}\hat{\mathbf{z}})\cdot\mathbf{I}}_{H_0}
+\underbrace{\tfrac12\big(S_+h_-+S_-h_+\big)}_{H_1}\\
&+\underbrace{\Big(-\omega_nI_z+P\big[(\hat{\mathbf{u}}\cdot\mathbf{I})^2-\tfrac23\big]\Big)}_{V}.
\end{aligned}
\label{E_H_split}
\end{equation}
$H_0$ leaves the electron state unchanged, $H_1$ flips the electron across $\omega_e$, and $V$ acts on the nucleus alone. Since $\omega_e\gg A\gg|P|>\omega_n$ (Appendix~A), $\omega_e$ separates $\uparrow$ and $\downarrow$, $H_0$ splits each into three nuclear sublevels, and $H_1$ and $V$ are perturbations.

\paragraph{Nuclear quantization axis.}
Without $H_1$ the $\uparrow$ and $\downarrow$ blocks separate. Setting $S_z=\pm\tfrac12$ and removing $\pm\omega_e/2$ leaves
\begin{equation}
H^{(\pm)}_n=\pm\tfrac12(\mathsf{A}\hat{\mathbf{z}})\cdot\mathbf{I}+V=\pm\tfrac12K\,\hat{\mathbf{n}}\cdot\mathbf{I}+V,
\qquad K\hat{\mathbf{n}}\equiv\mathsf{A}\hat{\mathbf{z}},
\label{E_Hn}
\end{equation}
with $K$ of Eq.~(A3). Since $K/2\gg|V|$, the nucleus is quantized along $\hat{\mathbf{n}}$, with the same eigenstates $\ket{m}$ of $\hat{\mathbf{n}}\cdot\mathbf{I}$ in both electron levels and energies $\pm mK/2$.

\paragraph{First order: three effective P$_1$ spins.}
The Larmor frequency of species $m$ is the splitting of the two sublevels sharing that $m$,
\begin{equation}
\omega_L(m)=E(\uparrow,m)-E(\downarrow,m)=\omega_e+mK,
\label{E_first}
\end{equation}
since $\bra{m}V\ket{m}$ shifts both levels equally. An operator acting on the electron alone, such as $S_x$, leaves the nucleus unchanged ($\bra{\downarrow,m'}S_x\ket{\uparrow,m}=\tfrac12\delta_{mm'}$), so only the three $m$-conserving transitions carry intensity and the center acts as three P$_1$ spins at $\omega_e+K$, $\omega_e$, and $\omega_e-K$, each with weight $\tfrac13$. The second-order terms of Eq.~(A2) follow.

\paragraph{Second-order electron shift.}
$H_1$ connects $\ket{\uparrow,m}$ only to $\ket{\downarrow,m'}$, with element $\tfrac12\bra{m'}h_+\ket{m}$, so
\begin{equation}
\Delta E(\uparrow,m)=\sum_{m'}\frac{|\bra{m'}h_+\ket{m}|^2}{4\omega_e}=\frac{1}{4\omega_e}\bra{m}h_-h_+\ket{m},
\label{E_dEup}
\end{equation}
where $\omega_e+(m+m')K/2\to\omega_e$ in the denominator (the difference is third order) and completeness includes all virtual nuclear flips $m\to m'\to m$. Likewise $\Delta E(\downarrow,m)=-\bra{m}h_+h_-\ket{m}/4\omega_e$, and
\begin{equation}
\begin{aligned}
\omega^{(2e)}(m)&=\frac{1}{2\omega_e}\bra{m}h_x^2+h_y^2\ket{m}\\
&=\frac{1}{2\omega_e}\Big[\bra{m}\mathbf{I}\cdot\mathsf{A}^2\cdot\mathbf{I}\ket{m}-K^2m^2\Big].
\end{aligned}
\label{E_w2e}
\end{equation}
For $I=1$ quantized along $\hat{\mathbf{n}}$, $\bra{m}\mathbf{I}\cdot\mathsf{X}\cdot\mathbf{I}\ket{m}=\mathsf{X}_{nn}m^2+\tfrac{2-m^2}{2}\big(\mathrm{Tr}\,\mathsf{X}-\mathsf{X}_{nn}\big)$, with $\mathrm{Tr}\,\mathsf{A}^2=A_{\parallel}^2+2A_{\perp}^2$.

\paragraph{Second-order nuclear shift.}
The unperturbed nuclear energies are $\pm mK/2$ in the two electron levels, so the second-order shifts from $V$ are equal and opposite and add in the transition frequency,
\begin{equation}
\omega^{(2n)}(m)=\frac{4}{K}\sum_{m'\neq m}\frac{|\bra{m'}V\ket{m}|^2}{m-m'},
\label{E_w2n}
\end{equation}
non-zero only when $\hat{\mathbf{n}}\neq\hat{\mathbf{u}}$, and with $\sum_m\omega^{(2n)}(m)=0$.